%% file: main.tex
\pdfoutput=1
\documentclass[11pt, a4paper, logo, copyright]{googledeepmind}
\input{preamble}

\usepackage{etoolbox}
\usepackage{placeins}

\hypersetup{
  pdftitle={OPERA Technical Report},
  pdfauthor={OPERA Team},
  pdfkeywords={recommender systems; multi-stage ranking cascade; model unification; serving efficiency; re-ranking; industrial deployment}
}

\title{OPERA Technical Report}

\author{%
  OPERA Team}


\begin{document}
\begin{abstract}
Industrial recommendation feeds serving tens of millions of daily active users interleave heterogeneous content (product videos, short dramas, live streams, and ads) on one page. Conventional cascades decouple fine ranking from cross-source blending, redundantly re-scoring retained candidates across isolated pipelines while limiting re-ranking to a few dozen items per request. We present \sys{} (\operaInit{O}ne-\operaInit{P}ass \operaInit{E}stimation for \operaInit{R}anking and \operaInit{A}llocation of Heterogeneous Content), a production redesign that unifies pointwise prediction vertically across stages and horizontally across content types while decoupling shared estimation from business-specific allocation. \sys{} (1)~unifies event tracking, labels, and multi-task scoring in a shared model (\ovt{}) with sample-type-aware feature masking; (2)~validates cross-stage agreement via production replay before merging fine ranking and blending into one-pass serving, while relocating position-dependent policies to the served order; and (3)~reinvests the reclaimed latency into business-specific delivery channels and type-based slot reservation for heuristic and generative sequence generation, scaling re-ranking roughly eightfold to hundreds of candidates with minimal net latency overhead.
\par\smallskip\noindent
Deployed across our video feed in 2025--2026, a joint A/B test lifted effective consumption PV by \metricHi{13.36\%} and item-page views (IPV) by \metricHi{12.01\%}, alongside higher order and add-to-cart counts; on an evaluated traffic subset, page-level diversity satisfaction rose by $26.12$ percentage points over the legacy baseline. Pool-size studies show that candidate-pool scaling depends on aligned allocation rules and fusion weights, while exposure guardrails govern the production operating point. Extending this design to a purchase-oriented feed via service colocation scaled re-ranking to roughly a thousand candidates, lifting attributed orders and transaction value.
\end{abstract}
\maketitle

\clearpage
\begingroup
\small
\setlength{\parskip}{0pt}
\makeatletter
\patchcmd{\l@section}{1.0em \@plus\p@}{2.5pt}{}{\PackageWarning{OPERA}{TOC section spacing not applied}}
\makeatother
\tableofcontents
\endgroup
\clearpage

\input{sections/00_front}
\input{sections/01_pillar1}
\input{sections/02_pillar2}
\input{sections/03_pillar3}
\input{sections/04_back}

\clearpage
\phantomsection
\addcontentsline{toc}{section}{\refname}
\setlength{\bibsep}{4pt plus 1pt minus 1pt}
\bibliography{references}

\input{sections/05_appendix}

\end{document}

%% file: preamble.tex
\usepackage{bm}
\usepackage{array}
\usepackage{multirow}
\usepackage{longtable}

\definecolor{TableHeader}{HTML}{DCE8EF}
\definecolor{TableStripe}{HTML}{F1F5F7}
\definecolor{OperaAccent}{HTML}{C84B00}
\definecolor{MetricAccent}{HTML}{C84B00}
\newcommand{\operaInit}[1]{\textcolor{OperaAccent}{\textbf{#1}}}
\newcommand{\metricHi}[1]{\textcolor{MetricAccent}{\textbf{#1}}}
\newcolumntype{L}[1]{>{\raggedright\arraybackslash}p{#1}}
\AddToHook{env/table/begin}{%
  \setlength{\tabcolsep}{4pt}%
}

\usepackage{algorithm}
\usepackage{algpseudocode}

\usepackage[numbers,square,sort&compress]{natbib}
\usepackage{xurl}

\newcommand{\sys}{\textsc{Opera}}
\newcommand{\ovt}{\textsc{Overture}}

%% file: sections/00_front.tex
\section{Introduction and Problem Setting}\label{sec:intro}

\subsection{Heterogeneous Recommendation Pipelines}\label{subsec:cascade-cost}\label{subsec:scenario}

Large consumer apps often offer short videos, live streaming, short-form drama, and other content services within the same product. Each business may have a dedicated tab backed by its own recommendation pipeline. Their business objectives and data distributions can differ substantially, so these pipelines are often developed and maintained by separate teams, each iterating on the models and policies suited to its business.

A tab centered on one business also recommends content from other businesses to support the user's broader interests and overall experience. These businesses compete for positions on the same page, despite having different objectives and delivery requirements. The recommender must select suitable candidates for each business and decide how to present them together.

A conventional pipeline uses two pointwise prediction stages to balance specialized model development with the cost of supporting multiple businesses. Fine ranking predicts outcomes for items from the tab's primary business. Blending scores the full mixed candidate set, covering all business types present at that stage. This division lets the primary business develop its specialized fine-ranking model while blending provides the prediction coverage needed for cross-business traffic allocation. Primary-business candidates retained after fine ranking pass through both scoring stages.

Our system is a concrete example: a video recommendation feed that combines product-related and non-product content and serves tens of millions of daily active users. The broader deployment supports short videos, live streaming, the follow feed, and short-form drama; candidate sources also include image--text posts and advertisements. In the legacy video pipeline, fine ranking scored the primary video candidates. The retained videos then joined candidates from live streaming, advertising, and other sources, and a separate blending model scored the entire mixed batch.

Figure~\ref{fig:business-pipelines} illustrates the video and live-stream entry points. A click on the home page selects a complete pipeline spanning recall, pre-ranking, fine ranking, blending, and re-ranking. Live-stream fine-ranking outputs enter video blending, and video fine-ranking outputs enter live-stream blending. The video feed itself also has distinct exposure requirements: short-form drama is a content type, while cold-start status identifies items that need exposure opportunities and can span content types.

\input{figures/fig0_business_pipelines}

Table~\ref{tab:cascade-stages} summarizes the candidate counts and processing at each stage in the legacy video feed.

\begin{table}[!htbp]
\centering
\caption{The legacy five-stage video recommendation pipeline. Candidate counts are approximate and shown as input $\rightarrow$ output, before OPERA increased the number of candidates reaching re-ranking.}
\label{tab:cascade-stages}
\begin{tabular}{L{0.15\linewidth} L{0.27\linewidth} L{0.51\linewidth}}
\toprule
\rowcolor{TableHeader}
Stage & Candidate count & Processing \\
\midrule
Recall & $10^9 \rightarrow 10^4$ & Retrieve candidates through parallel, business-specific channels \\
\rowcolor{TableStripe}
Pre-ranking & $10^4 \rightarrow 10^3$ & Filter candidates with a lightweight scoring model \\
\textbf{Fine ranking} & $10^3 \rightarrow \text{tens}$ & Pointwise prediction with the primary business's model \\
\rowcolor{TableStripe}
\textbf{Blending} & Tens $\rightarrow$ tens & Pointwise scoring across content types, value alignment, and score fusion \\
Re-ranking & Tens $\rightarrow$ single digits & Construct the final page under diversity and business constraints \\
\bottomrule
\end{tabular}
\end{table}

\Needspace{5\baselineskip}
Recall and pre-ranking are outside the redesign; Section~\ref{subsec:merge-conditions}
uses them to explain the limits of stage merging. We focus on fine ranking and blending
because they are adjacent, both use pointwise prediction, and account for much of the
computation in the three stages considered here. Their overlapping work makes them the
main opportunity for consolidation.

\begin{samepage}
The design problem is to share prediction work across stages while preserving the different selection objectives, delivery requirements, and page-level diversity constraints of the businesses sharing the feed.\par
\end{samepage}

\FloatBarrier
\subsection{Challenges in Scoring and Traffic Allocation}\label{subsec:why-unify}

\paragraph{Repeated prediction and maintenance.}
For videos retained after fine ranking, blending ran the consumption and interaction predictions a second time, adding inference and feature-transmission costs. Each stage also maintained its own event tracking, training samples, features, and model. Their predictions were not directly comparable, and diagnosing disagreements required reconciling both data paths. Separate fusion formulas and objective weights could further change a candidate's position between stages. Maintaining the same capabilities twice increased engineering work, while changes to allocation policies and logging often depended on engineering releases.

\paragraph{Business-specific goals and page-level constraints.}
Different content types prioritize outcomes such as watch time or product-detail clicks, yet share pages with delivery commitments and diversity constraints. A single selection formula couples their objectives, while fixing specific cards before page generation limits the choices available to satisfy diversity rules. With only a few dozen candidates divided among content types, each type has few alternatives. The system therefore needs business-specific selection and sufficient flexibility to compose a page. A larger candidate pool provides more options, but its transmission, prediction, and search costs must fit the serving latency budget.

\subsection{Problem Setting and Notation}\label{subsec:problem}

Let $x$ denote a candidate item, $\mathbf{u}$ the user features, and $\mathcal{C}$ the
context (including the cross-source candidate composition). For an item forwarded from
fine ranking to blending, the legacy path runs two prediction passes:
\begin{equation}
  s_{\text{fine}} = f_{\text{fine}}(x, \mathbf{u}), \qquad
  s_{\text{blend}} = f_{\text{blend}}(x, \mathbf{u}, \mathcal{C}).
  \label{eq:two-pass}
\end{equation}
Under one-pass serving, the shared scorer, denoted \ovt{}, computes:
\begin{equation}
  s_{\text{unified}} = f_{\text{unified}}(x, \mathbf{u}, \mathcal{C})
  = \text{\ovt{}}(x, \mathbf{u}, \mathcal{C}).
  \label{eq:unified}
\end{equation}
Here the scoring outputs are vectors of task predictions. Each stage subsequently combines those predictions using its own fusion formula. Sharing model parameters does not establish that independently assembled serving requests produce identical outputs; Section~\ref{subsec:equivalence} measures their agreement before the second invocation is removed.
The re-ranking stage seeks a page order over the
candidate set $\mathcal{Q}$,
\begin{equation}
  \pi^{\star} = \arg\max_{\pi\in\Pi(\mathcal{Q})} V(\pi),
  \label{eq:rerank-opt}
\end{equation}
where $V$ is the page value and $\Pi(\mathcal{Q})$ contains the page sequences allowed by the slot rules and other hard constraints. Soft diversity penalties can affect $V$ without excluding a sequence. Section~\ref{sec:pillar3} describes how we change both the candidates allowed in each slot and the size of $\mathcal{Q}$. Its heuristic generator uses a separate search score to propose sequences for page evaluation (Section~\ref{subsec:generator}); it does not guarantee the optimum in Eq.~\eqref{eq:rerank-opt}.

The report addresses three research questions, one for each pillar:

\begin{itemize}
  \item \textbf{RQ1: What quality trade-offs arise from sharing data and model parameters?} (training and data layers)
    $\rightarrow$ Pillar~1: a staged migration example and quality and consistency evidence for the fused model
    (Sections~\ref{sec:migration}, \ref{sec:modeleval}, and~\ref{subsec:consistency}).
  \item \textbf{RQ2: Can the two stages safely share one inference call?} (serving layer)
    $\rightarrow$ Pillar~2: replay comparisons, four serving changes, and a breakdown of
    the latency savings (Section~\ref{sec:pillar2}).
  \item \textbf{RQ3: How can the unified pipeline support different business objectives and
    more candidates at re-ranking?} (allocation and scale) $\rightarrow$ Pillar~3: allocation
    mechanisms, candidate counts, and the breakdown of diversity-constraint satisfaction
    (Section~\ref{sec:pillar3}).
\end{itemize}

\subsection{OPERA and Contributions}\label{subsec:opera-pillars}\label{subsec:contributions}

\sys{} takes its name from \operaInit{O}ne-\operaInit{P}ass \operaInit{E}stimation for \operaInit{R}anking and
\operaInit{A}llocation of Heterogeneous Content. It brings heterogeneous content into a shared recommendation pipeline while preserving each business's objectives and delivery requirements.

\begin{samepage}
The shared scorer, \ovt{}, evaluates each item once, and its predictions are reused in fine ranking and blending. Business-specific selection and page-level re-ranking then assemble mixed-content feeds from hundreds of candidates, subject to delivery and diversity constraints. Here, \emph{one-pass scoring} refers only to the merged pointwise predictor; source-specific retrieval and ranking models, as well as separate page-level evaluation, lie outside that boundary.\par
\end{samepage}

The redesign combines scoring across adjacent stages, which we refer to as vertical unification. Because \ovt{} also serves several content types and objectives, it shares computation horizontally as well. Section~\ref{subsec:rw-vertical} compares the stage merge with prior work.

\begin{itemize}
  \item \textbf{A shared data pipeline and scorer.} We unify event tracking and labels across all three ranking stages through one tracking API and label table. The blending item table fell to roughly a quarter of its former size, and next-day samples became available about eight hours earlier. The real-time aggregation window captures $99.6\%$ of complete first--last play-event pairs. On video, offline quality remains close to the fine-ranking baseline (Table~\ref{tab:gauc-blend}).
  \item \textbf{One inference call for two stages.} A replay of production candidates gave NDCG above $0.997$ on all five evaluated objectives. The merge reduced response time by $9$\,ms with core metrics flat. In a separate measurement, the serving architecture rollout reduced protocol field keys by approximately $88.5\%$, peak-mean response time by $31$\,ms, P99 by $61$\,ms, and P99.9 by $70$\,ms. The measured failure rate fell from $0.06\%$ to $0.0\%$ and the empty-result rate from $0.11\%$ to $0.04\%$ (Section~\ref{sec:pillar2}).
  \item \textbf{Business-specific traffic allocation within a shared pipeline.} Configurable channels express distinct objectives, and type-pinning lets eligible cards compete for slots. In the joint experiment with new allocation rules and more candidates for re-ranking, consumption PV increased by $5.70\%$, effective consumption PV by $13.36\%$, and IPV by $12.01\%$. On a subset of evaluated traffic, page-level diversity-constraint satisfaction increased by $26.12$ percentage points over the legacy baseline with the larger candidate set (Section~\ref{sec:pillar3}).
  \item \textbf{Scaling re-ranking to hundreds of candidates per request.} At full rollout, roughly $8\times$ as many candidates reach the final re-ranker as in the original video feed. Lightweight diversification in fine ranking reduces the cost of preparing the larger pool, while parallel sequence generation limits the downstream latency. With both changes in place, the online test measured a net latency increase of $1$\,ms (Section~\ref{sec:expansion}).
  \item \textbf{Measuring the trade-offs of re-ranking more candidates.} In Pillar~2, changing the fusion weights at $4\times$ reversed a watch-time loss. With the Pillar~3 allocation rules in place, the share of a monitored card subtype determined how many candidates to forward per request at rollout (Sections~\ref{subsec:expansion-only} and~\ref{subsec:p3-pool-size}).
\end{itemize}

Section~\ref{sec:related} reviews prior work, and Section~\ref{sec:overview} presents the architecture, implementation dependencies, and evaluation conventions. Sections~\ref{sec:pillar1}--\ref{sec:pillar3} describe the three pillars and their results; Section~\ref{sec:discussion} discusses deployment lessons and remaining challenges, and Section~\ref{sec:conclusion} concludes with future work.

\section{Related Work}\label{sec:related}

Recommendation systems consolidate models along two dimensions. Horizontal unification shares a model across businesses, domains, or tasks. Vertical unification shares work across stages of the serving cascade. Within vertical unification, joint training and a shared deployment address different costs.

\subsection{Horizontal Unification: One Model for Many Businesses, Domains, and
Objectives}\label{subsec:rw-horizontal}

Industrial recommendation commonly separates candidate retrieval from ranking, as in YouTube's two-stage system~\citep{covington2016deep}; COLD studies the quality--cost tradeoff of an intermediate pre-ranking stage~\citep{wang2020cold}. Within a stage, DIN and SIM model candidate-dependent user interests~\citep{zhou2018deep,pi2019search}, while SASRec models a user's interaction history for next-item recommendation~\citep{kang2018self}. Other models infer interests from social ties and post topics~\citep{chen2023neural,chen2023topic} or use meta-paths to generalize from past behavior~\citep{chen2022meta}. These works improve the predictor or its inputs; they do not by themselves remove a downstream inference call.

Cross-domain models address selection and preference bias~\citep{domainbias}. MMoE learns task-dependent combinations of shared experts~\citep{ma2018mmoe}, and PLE separates shared and task-specific experts to manage conflicting objectives~\citep{tang2020ple}. PEPNet uses personalized prior information to support multi-domain and multi-task prediction~\citep{chang2021pepnet}. Earlier work infers latent components of explicit ratings~\citep{chen2019preference} or jointly predicts criterion-specific and overall ratings~\citep{fan2023improving}. Our feed instead uses behavioral labels.

MV-HAN combines multiple content views in a two-tower retrieval model~\citep{fan2022mv}, and FVAE learns reusable user representations from large-scale, multi-field data~\citep{fan2022field}. SkinAdvisor~\citep{fan2026skinadvisor} uses pretrained PPPNE graph embeddings~\citep{fan2022pppne} to forecast sales of unreleased game skins. At the ranking stage, UGR addresses heterogeneous e-commerce recommendation with a generative architecture~\citep{shao2026ugr}, while the industrial-search UniRank framework combines multiple ranking objectives in an LLM~\citep{ye2026unirank}.

Model scaling is complementary to this sharing. Large sequential recommendation models, HSTU, Wukong, and ULTRA-HSTU study how model capacity and systems design affect quality and computational cost~\citep{li2023scaling,zhai2024actions,zhang2024wukong,ding2026bending}. UniFormer proposes a unified architecture for model-centric scaling~\citep{chen2026uniformer}. A separate benchmark also named UniRank evaluates the combination of sequential modeling and feature interaction across 15 ranking models~\citep{li2026unirankbench}. Despite the shared name, this benchmark is distinct from the industrial-search UniRank framework described above.

\ovt{} takes video, advertising, and live-streaming inputs because it inherits the coverage of the blending model. It uses sample-type-aware masking to enable only the features available to a given content type (Section~\ref{subsec:feature-mask}). Our evaluation centers on whether fine ranking and blending can reuse the same inference.

\subsection{Vertical Unification: Joint Optimization and Structural Merging Across Cascade
Stages}\label{subsec:rw-vertical}

Joint optimization coordinates the objectives of existing cascade stages. Prior work jointly optimizes cascade rankers while accounting for feature-acquisition and evaluation costs~\citep{gallagher2019cascade}, models the cascade as jointly optimizable flows~\citep{rankflow2022}, or trains the cascade as one network against a system-level objective~\citep{lcron2025}.

A second line of work changes the serving topology itself. Early-fusion designs combine generative retrieval and target-aware ranking~\citep{unique2026}. Pinterest integrates ranking into a unified model to reduce serving cost~\citep{pinterest2026unified}, and OneRanker combines generation and ranking in an advertising system~\citep{onranker2026}.

\sys{} changes the serving topology at the fine-ranking/blending boundary. It retains pointwise prediction and removes the second invocation after measuring its effect on scores and rank order (Section~\ref{subsec:equivalence}). This boundary lets us account for the saved inference and cross-service transmission, then measure how much of that headroom re-ranking more candidates requires.

Joint optimization asks how one stage affects downstream objectives. Reusing a result requires a different check. In ad retrieval, a safe region determines when context changes preserve the top-$k$ result~\citep{adsafe}. For fine ranking and blending, we therefore compare scores on the same candidates, identify where the later stage's business rules will run, and measure the revised request path end to end. We use replay for the score comparison and architecture checks and online experiments for the remaining questions.

Retrieval methods such as path-based matching~\citep{pathmatching} choose which items enter the pool. Fine ranking and blending already share much of their input. Our result therefore depends on the overlap between the adjacent stages and on their common pointwise prediction tasks. The conditions in Section~\ref{subsec:merge-conditions} describe how to test for a comparable opportunity in another cascade.

\subsection{Whole-Page Optimization, Re-Ranking, and Candidate
Generation}\label{subsec:rw-rerank}

Listwise re-ranking models the context formed by the candidates being ordered. DLCM uses a recurrent model to refine a ranked list using its local context~\citep{ai2018dlcm}; PRM uses personalized self-attention over the recommendation list~\citep{pei2019prm}. This candidate-list context differs from the historical interaction sequence modeled by SASRec. GRN explicitly separates a context-aware evaluator from a generator that constructs the list one item at a time~\citep{feng2021grn}. More recently, SORT-Gen combines list-level multi-objective value estimation with efficient, diversity-aware generation in a deployed Taobao system~\citep{meng2025sortgen}. These approaches provide useful context for our generator--evaluator organization, without implying that our configurable beam search uses the same learned generator. Our experiments focus on the serving headroom and constraints that make a larger re-ranking pool practical.

Diverse top-$k$ retrieval can bound the number of items from each group~\citep{diversetopk}. Maximal Marginal Relevance (MMR) trades relevance against redundancy when selecting items~\citep{carbonell1998mmr}. Our diversity constraints impose attribute caps, while separate slot rules reserve business-specific positions; their effect depends on both the candidate pool and where the rules run in the cascade.

Candidate supply is a related but distinct issue. URED recycles high-scored, unexposed items through a recall channel~\citep{fan2026waste}. In \sys{}, we tested forwarding more candidates from the current request into re-ranking under a fixed scoring pipeline (Section~\ref{subsec:expansion-only}). Section~\ref{sec:distribution} describes how the downstream generator uses that larger pool while respecting business-specific slot requirements.

\subsection{Multi-Objective and Multi-Stakeholder Recommendation}\label{subsec:rw-distribution}

\citet{fan2026uniboost} coordinate traffic allocation across content sources. Other work studies stakeholder objectives~\citep{boutilier2024recommender}, exposure fairness among items within a group~\citep{ingroup}, and long-term value prediction from short-term signals~\citep{chen2026long}. In game matchmaking, CUPID balances match fairness with players' role preferences~\citep{fan2024cupid}. \sys{} adds configurable candidate-selection channels and relaxes slot constraints on top of a common scorer. The remaining cross-stage mismatch in fusion weights is discussed in Section~\ref{subsec:local-optimum}.

\subsection{Technical Debt and Architectural Evolution in ML Systems}\label{subsec:rw-debt}

\citet{sculley2015hidden} describe how dependencies around a model create technical debt, and \citet{paleyes2022challenges} survey deployment challenges through case studies. DLRM studies recommendation architectures~\citep{naumov2019dlrm}, TT-Rec compresses embedding tables~\citep{yin2021ttrec}, and \citet{acun2021understanding} examine hardware and model choices for training. At serving time, PRETZEL shares computation across pipelines~\citep{pretzel}, Raven optimizes prediction queries~\citep{raven}, and FEBench benchmarks real-time feature extraction~\citep{febench}. \citet{kohavi2020trustworthy} discuss methodology for online experimentation.

Our measurements track protocol size, inference count, and peak response time through a production migration. We also report the incremental latency cost of using the larger re-ranking pool (Section~\ref{subsec:rt-budget}).

\subsection{Positioning}\label{subsec:rw-positioning}

Table~\ref{tab:positioning} contrasts the lines of work along the axes defined above.

\begin{table}[!htbp]
\centering
\caption{Scope of related work and the corresponding question examined in this report. The rows describe representative approaches, not claims that every paper in a category has the same deployment or evaluation.}
\label{tab:positioning}
\small
\begin{tabular}{L{0.24\linewidth} L{0.31\linewidth} L{0.38\linewidth}}
\toprule
\rowcolor{TableHeader}
Line of work & Primary focus & Relation to \sys{} \\
\midrule
Horizontal model sharing~\citep{ma2018mmoe,tang2020ple,chang2021pepnet} &
  Representations and parameters shared across tasks or domains &
  Supports the shared predictor; shared parameters alone do not establish that two serving calls are redundant. \\
\rowcolor{TableStripe}
Cascade joint optimization~\citep{gallagher2019cascade,rankflow2022,lcron2025} &
  Training stages against cascade-level objectives and costs &
  Addresses cross-stage coordination. LCRON reports both public benchmarks and industrial applications; our focus is the measured removal of an adjacent scoring call. \\
Retrieval--ranking unification~\citep{unique2026,pinterest2026unified,onranker2026} &
  Shared generation/retrieval and ranking computation &
  Changes the computation across a different stage boundary. \sys{} studies fine ranking and blending, where many candidates and pointwise tasks overlap. \\
\rowcolor{TableStripe}
Listwise re-ranking and generation~\citep{ai2018dlcm,pei2019prm,feng2021grn} &
  Candidate interactions and construction of the displayed list &
  Provides the context for page-level decisions. We examine configurable constraints and how re-ranking more candidates affects latency and page quality. \\
Value alignment and recommendation ecosystems~\citep{fan2026uniboost,boutilier2024recommender} &
  Allocation objectives and interactions among stakeholders &
  Explains why a common scorer still requires explicit allocation rules and compatible fusion weights. \\
\rowcolor{TableStripe}
\textbf{This report (\sys{})} &
  Shared data and model, one-pass serving, then traffic allocation and re-ranking at scale &
  Measures scoring agreement in replay, serving savings online, and the latency and business impact of re-ranking more candidates. \\
\bottomrule
\end{tabular}
\end{table}

\section{\sys{} Overview}\label{sec:overview}

\subsection{Design Principles}\label{subsec:principles}

Three principles connect the shared scorer to heterogeneous-content allocation:

\begin{enumerate}
  \item \textbf{Share predictions across stages.} Maintain common event definitions, sample-production logic, and prediction parameters once. Reuse the resulting predictions through the selection and fusion rules each stage needs (Sections~\ref{sec:pillar1} and~\ref{sec:onepoint}).
  \item \textbf{Preserve business-specific objectives and delivery requirements.} Shared predictions provide common inputs for allocation; configurable channels and slot rules retain each business's choices. Sequence generation then constructs pages under those requirements (Section~\ref{sec:pillar3}).
  \item \textbf{Free up serving time for more re-ranking candidates.} Measure the savings from serving unification before adding allocation mechanisms and larger candidate sets (Sections~\ref{subsec:p2-budget} and~\ref{sec:expansion}).
\end{enumerate}

Section~\ref{sec:discussion} explains the deployment practices supporting these choices, including staged validation, reversible rollouts, and checks that position-dependent policies use the final served order.

\FloatBarrier
\subsection{Changes by Pipeline Layer}\label{subsec:pillar-map}

\input{figures/fig2_framework}

Figure~\ref{fig:framework} shows the dependencies between the three phases. Pillar~1 introduces a shared model whose quality and content-specific trade-offs must be evaluated before its two serving calls can be consolidated. Pillar~2 removes the repeated inference and supplies the latency budget and common interfaces used by Pillar~3. Table~\ref{tab:pillar-overview} connects each phase to its validation results.

Figure~\ref{fig:online-serving} places these changes on the online serving path. Video, advertising, and live-stream pipelines retrieve and rank candidates in parallel before forwarding them to cross-source blending. The video fine-ranking predictor (A) scores its full input pool before candidate selection. The blending predictor (B) then scores the mixed pool, including the videos already evaluated at A. Blending uses these predictions for value alignment and fusion, and re-ranking assembles the page served to the user.

The lower panel identifies what OPERA consolidates. Pillar~1 replaces predictors A and B with the shared \ovt{} model. Pillar~2 removes the repeated inference: each item is evaluated once, and its predictions travel with it for reuse downstream. Fine-ranking selection and cross-source blending consume the same model outputs while retaining the selection and value-fusion logic needed at each stage.

\input{figures/fig1b_online_serving}

Figure~\ref{fig:m1-arch} in Section~\ref{sec:pillar2} details the service interfaces that support this online path.

\begin{table}[!htbp]
\centering
\caption{The three pillars: layers modified, direct outputs, main evidence, and hand-off
relationships.}
\label{tab:pillar-overview}
\small
\begin{tabular}{L{0.16\linewidth} L{0.13\linewidth} L{0.20\linewidth} L{0.21\linewidth} L{0.19\linewidth}}
\toprule
\rowcolor{TableHeader}
Pillar & Layers modified & Direct output & Main evidence & Hand-off \\
\midrule
1: Sample \& model unification & Collection / data / training &
  One sample system; one model, \ovt{} &
  Per-content quality; masking ablation; online A/B; Top-$N$ agreement &
  Establishes the shared model's quality before serving consolidation \\
2: Serving consolidation & Serving &
  One-pass scoring; 31ms latency saving; faster iteration &
  Scoring agreement, latency, failure rate, and early pool-size trial &
  Provides latency headroom and configurable interfaces for Pillar 3 \\
3: Traffic allocation \& re-ranking at scale & Allocation / scale &
  Business-specific policies; hundreds of candidates per request (roughly $8\times$) &
  Joint A/B, pool-size trial with exposure guardrail, diversity-constraint satisfaction $+26.12$\,pt vs.\ legacy (on a traffic subset) &
  Preserves headroom for further improvements to \ovt{} \\
\bottomrule
\end{tabular}
\end{table}

\FloatBarrier
\subsection{Implementation Route}\label{subsec:roadmap}

The algorithmic work followed the dependencies below. Operational preparation began earlier: we put orchestration and monitoring in place before sending traffic through the revised data, model, and candidate-selection paths (Section~\ref{sec:deployment}).

\begin{enumerate}
  \item \textbf{Samples $\rightarrow$ migration $\rightarrow$ fusion} (Pillar~1): fix the
    data foundation first, then migrate the models of all three stages onto shared
    samples. Fuse the fine-ranking and blending predictors into \ovt{}; retain the
    re-ranking model for sequence-level evaluation.
  \item \textbf{Validate the shared model before merging inference calls} (Pillar~1$\rightarrow$2):
    evaluate the shared model's quality and content-specific trade-offs first, then
    validate and consolidate its two serving calls.
  \item \textbf{Build shared interfaces, then add business-specific policies} (Pillar~2$\rightarrow$3):
    a shared pipeline still needs to accommodate the objectives of different content types.
    The configuration interfaces introduced in Pillar~2 let us add those policies without
    rebuilding the serving path for each business.
  \item \textbf{Mechanism before scale}: introduce the candidate-selection channels and type-pinning before raising the production candidate limit. Section~\ref{subsec:expansion-only} reports the early trial under the original rules. Section~\ref{subsec:p3-pool-size} explains the final choice under the new rules.
\end{enumerate}

\subsection{Evaluation Scope and Reporting Conventions}\label{subsec:metrics-convention}

We report each experiment against its own control.
Appendix~\ref{sec:app-metrics} defines the business metrics, page-level diversity-constraint satisfaction rate, and offline evaluation metrics.

\begin{itemize}
  \item \textbf{Metric family}: consumption PV, watch time, effective consumption PV,
    interaction PV and UV, IPV, order count, add-to-cart count, and subtype exposure share;
    the composite metric is the \emph{effective value
    score} (a weighted fusion of sub-metrics, representing user experience).
  \item \textbf{Internal magnitudes are stated relatively} (reporting convention of this
    English version). Absolute values that describe our own configuration---payload field
    counts, table sizes, sample-production clock times, and the original number of
    re-ranking candidates per request---are reported as ratios, orders of magnitude, or multiples rather than
    as raw numbers. Two normalized conventions follow from this.
    \emph{Re-ranking candidates per request.} The original video feed forwarded a few dozen cards per request to the final re-ranker. We use that count as the $1\times$ baseline.
    The production re-ranker now receives hundreds, roughly $8\times$ as many. Pillar~2 tested up to $10\times$ under the original allocation rules.
    Pillar~3 tested up to $16\times$ under its rollout configuration. We report mean interface
    response time relative to the legacy scheme. For end-to-end latency, we report
    absolute changes in milliseconds. Merging the two scoring calls saved $9$\,ms.
    The serving architecture rollout saved $31$\,ms at peak traffic, measured separately from the scoring merge.
  \item \textbf{Experimental comparisons.} We evaluate individual changes through ablations
    or separate A/B tests. The Pillar~3 joint A/B test combined the new allocation policies
    with more candidates for re-ranking and increased effective consumption PV by $13.36\%$.
    Each trial that varies the number of re-ranking candidates uses its own $1\times$ control. Pillar~2 tested the original
    fusion weights and included a separate $4\times$ comparison with adjusted weights
    (Table~\ref{tab:p2-pool-size}). Pillar~3 held its new allocation policies fixed while
    varying the number of candidates (Table~\ref{tab:p3-pool-size}).
\end{itemize}

%% file: figures/fig0_business_pipelines.tex
\begin{figure}[!t]
\centering
\includegraphics[width=\linewidth]{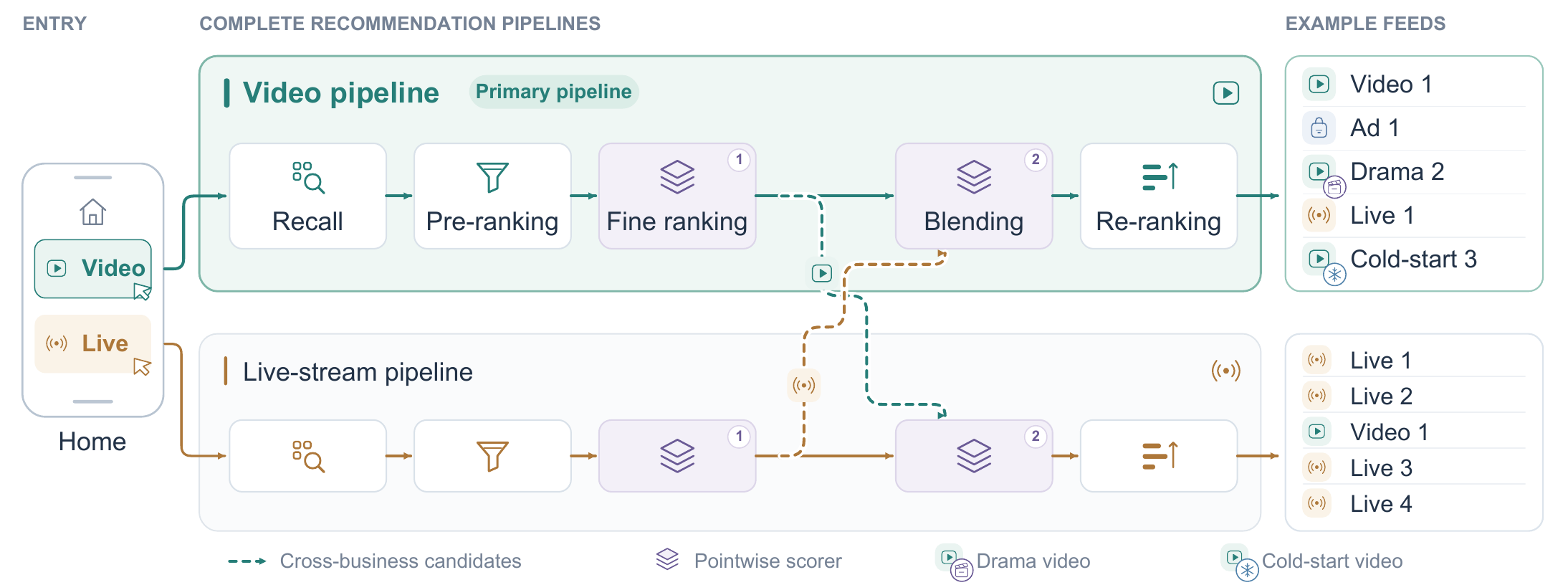}
\caption{Conventional business pipelines and mixed exposure sequences. The highlighted video pipeline is the focus of this report. Each outlined pipeline spans all five stages; aligned icons identify the same stages in the live-stream pipeline. Colored dashed arrows carry each business's fine-ranking outputs to the other pipeline's blending stage. The separate advertising upstream pipeline is omitted, while an ad remains in the video-feed example. Purple markers 1 and 2 denote primary-business and mixed-pool pointwise prediction. Exposure orders are illustrative, not fixed slot rules. Drama is a video content type; cold-start identifies items that need initial exposure and can span content types.}
\label{fig:business-pipelines}
\end{figure}

%% file: figures/fig2_framework.tex
\begin{figure}[!htbp]
\centering
\includegraphics[width=\linewidth]{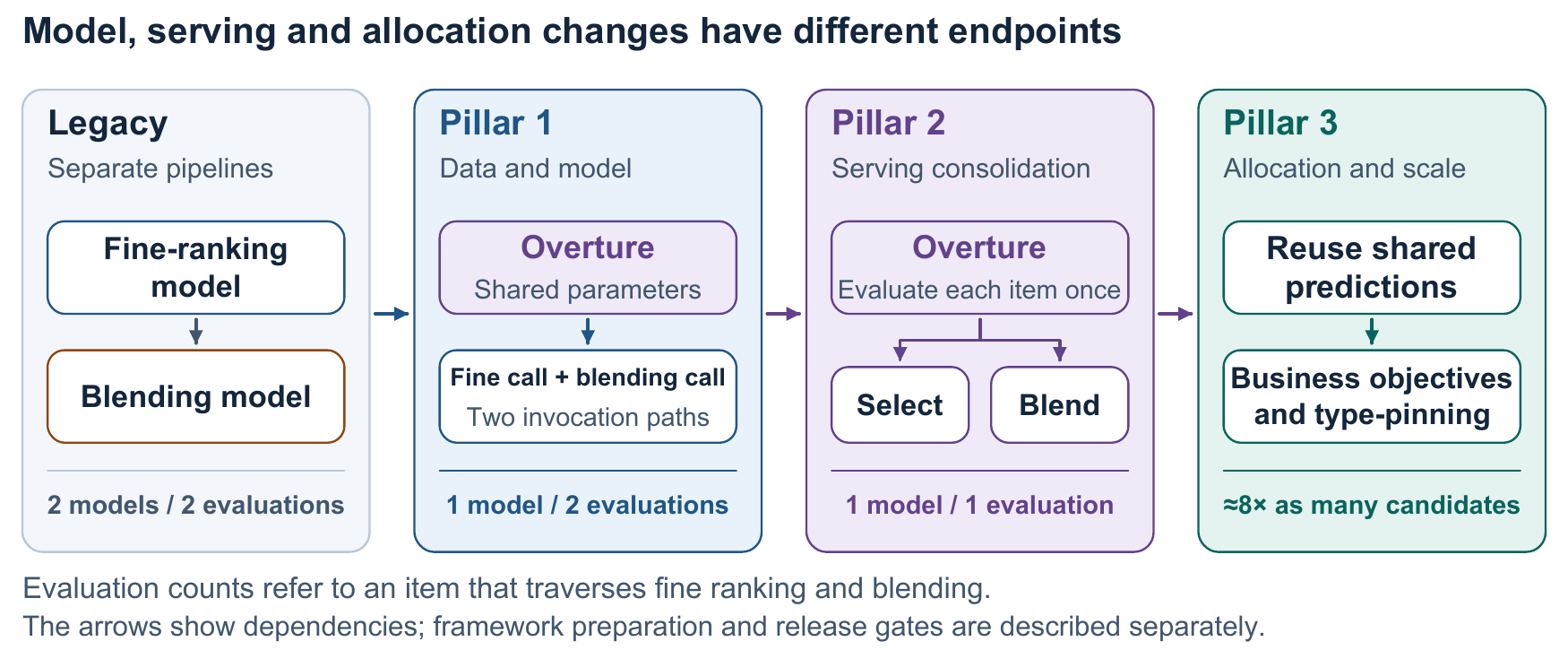}
\caption{How the three OPERA phases build on one another. Pillar~1 introduces a shared model but retains two inference calls. Pillar~2 reuses one evaluation for fine-ranking selection and blending. Pillar~3 changes the allocation rules and forwards more candidates to re-ranking. Evaluation counts refer to an item passing through both scoring stages; they exclude separate page-level evaluation.}
\label{fig:framework}
\end{figure}

%% file: figures/fig1b_online_serving.tex
\begin{figure}[!htbp]
\centering
\includegraphics[width=\linewidth]{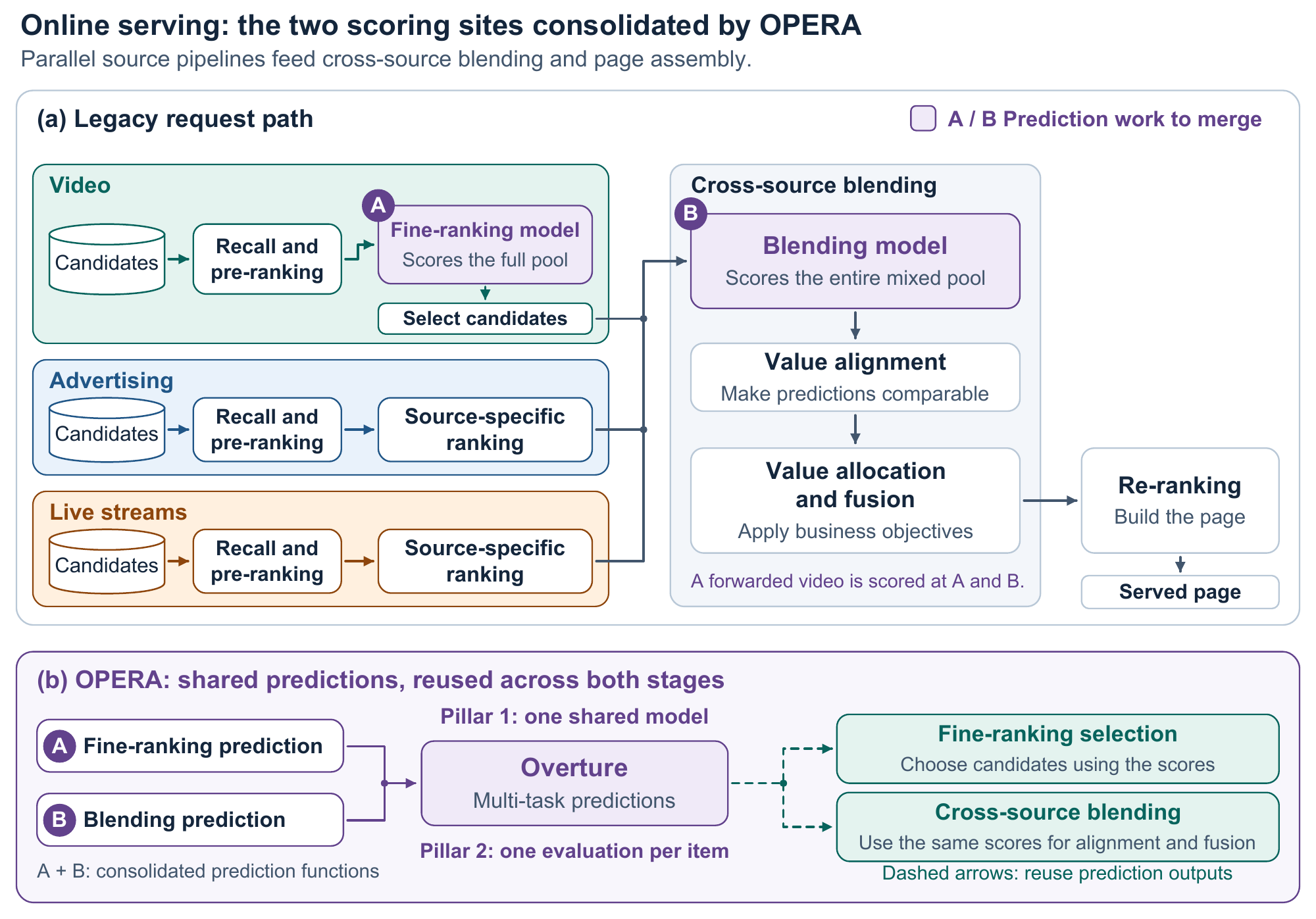}
\caption{The online serving path and the prediction work consolidated by OPERA. (a) Video, advertising, and live-stream pipelines feed cross-source blending, followed by re-ranking and page assembly. A and B mark fine-ranking and blending inference: each scores its full input pool, so a video forwarded from A to B is evaluated twice. (b) Pillar~1 unifies the two predictors as \ovt{}; Pillar~2 evaluates each item once and reuses its predictions for fine-ranking selection and blending.}
\label{fig:online-serving}
\end{figure}

%% file: sections/01_pillar1.tex
\section{Pillar 1: Unifying Samples and the Scoring Model}\label{sec:pillar1}

A shared predictor is useful only if its inputs and outputs retain their meaning across the stages that consume them. Pillar~1 addresses this requirement at two levels: common event and label definitions establish the data foundation, while aligned targets and content-type-aware inputs make one model usable by fine ranking and blending. Figure~\ref{fig:offline-pipelines} shows the consolidation within the OPERA framework of Figure~\ref{fig:framework}.

The experience suggests a sequence for similar migrations: align the data, check the effect on each stage, and then share model parameters. Data sharing covers fine ranking, blending, and re-ranking; predictor fusion covers only the first two, while re-ranking retains its sequence-level model. At the end of this chapter, both stages still invoke \ovt{} separately. The evidence below tests the shared model's quality and cross-stage agreement; Pillar~2 tests whether one invocation can replace both.

\input{figures/fig1_offline_pipeline}

\subsection{Designing a Shared Data Foundation}\label{sec:sample}\label{subsec:pipeline}

The useful boundary for data unification is between the meaning of a record and the way a task samples it. Event identity, feature definitions, and behavior semantics should be consistent across consumers. Training populations, feature applicability, and item-level or request-level sample structures can still differ. Figure~\ref{fig:sample-pipeline} illustrates this separation.

\subsubsection{Align Event and Feature Semantics}\label{subsec:sample-challenge}\label{subsec:tracking}

An item identifier alone does not identify an exposure: the same item can appear in several requests. A shared record therefore needs enough request and user context to associate feedback with the correct decision and its recorded features. Consistent feature names and a common assembly implementation make these records interpretable across stages. OPERA uses one tracking API and event stream for this purpose.

Labels need the same discipline. Differences in event filtering or joins can make apparently identical targets represent different outcomes. For the dense consumption head (Cons.~4), the first and last play events must be joined to the same impression to compute the label. Common behavior records provide the basis for target alignment; the population and threshold choices for each prediction task must also be explicit (Section~\ref{subsec:obj-align}). Consolidating label production in our implementation made next-day samples available roughly eight hours earlier.

\Needspace{8\baselineskip}
\subsubsection{Preserve Task-Specific Data Views}\label{subsec:label}\label{subsec:odl}

A shared source can support several training datasets. Sample selection determines which traffic and content types a task learns from; grouping determines whether an example represents an item or a whole request. In OPERA, fine ranking and blending consume pointwise examples, while re-ranking groups records by request. This allows stages to share event semantics while retaining the data structures their objectives require.

\input{figures/fig4_sample_pipeline}

Feature storage can follow the same principle. Common definitions do not require every content type to carry every field. Keeping type-specific fields separate avoids storing irrelevant features; partitioning our item table by content type reduced its size to roughly a quarter of the original. Feature applicability must also be enforced in the model, as examined in Section~\ref{subsec:feature-mask}.

Batch and real-time production can reuse event definitions and processing logic while differing in how long they wait for feedback. A shorter aggregation window improves freshness but can leave labels incomplete. Figure~\ref{fig:sample-pipeline}(b) reports the event coverage and label-agreement checks used to choose our window. Such checks expose the cost of delayed feedback; they do not measure model quality. Late events remain missing, and differences in sampling time can still change the training distribution.

The resulting validation has three distinct questions: do records and labels agree for the same exposure, does each task receive the population it needs, and does the changed training data preserve prediction quality? The first two concern data construction. The migration experiments address the third.

\subsection{Separating Data Migration from Parameter Sharing}\label{sec:migration}\label{subsec:mig-fine}\label{subsec:mig-blend}\label{subsec:mig-rerank}

Changing the data and sharing model parameters together makes regressions difficult to diagnose. We first migrated the stage models to the common data source. Each stage retained the sample selection and structure appropriate to its role: fine ranking remained video-focused, blending added previously missing request traffic, and re-ranking retained request-level examples. Feature alignment included pruning blending features with SHAP~\citep{lundberg2017shap}. These changes were evaluated before parameter sharing.

The fine-ranking migration illustrates why this separation matters. Moving to the shared samples increased watch time by $0.46\%$ but reduced IPV by $1.82\%$. Our diagnosis linked the IPV decline to a shift in the mean label under the unified definition, which changed scores and subsequent exposure. Adding sequence features then brought the cumulative changes to watch time $+1.45\%$ and IPV $+3.71\%$, both relative to the same legacy baseline. The two steps show that a data migration can alter business outcomes even before the architecture changes; the diagnosis does not isolate the label shift as the only cause.

This case supports treating sample migration as a model change with its own acceptance checks. It also separates the benefit of a common data foundation from the effect of sharing parameters. The remaining experiments focus on whether the shared predictor preserves useful specialization and supports reuse across stages.

\FloatBarrier
\subsection{One Scorer Across Stages and Content Types}\label{sec:overture}

Model sharing has two requirements: the architecture must retain the capacity needed by its tasks, and each input and output must have an explicit meaning for its consumers. For an item $x$ passing through both legacy stages,
\begin{equation}
s_{\text{fine}} = f_{\text{fine}}(x, \mathbf{u}), \qquad
s_{\text{blend}} = f_{\text{blend}}(x, \mathbf{u}, \mathcal{C}),
\label{eq:overture-two-pass}
\end{equation}
where $\mathbf{u}$ denotes user features and $\mathcal{C}$ the context, including candidate-set composition. The shared predictor replaces the two parameter sets with
\begin{equation}
s_{\text{unified}} = f_{\text{unified}}(x, \mathbf{u}, \mathcal{C}).
\label{eq:overture-unified}
\end{equation}
The stages can apply their own selection and fusion rules to these predictions. Sharing the predictor establishes this common interface; it does not yet remove either serving call.

\subsubsection{Retaining Specialization Within a Shared Architecture}\label{subsec:overture-baseline}

The legacy models offer different forms of specialization (Figure~\ref{fig:legacy-models}). Fine ranking uses the CGC expert-and-gate architecture from PLE~\citep{tang2020ple}: task-specific experts and four shared experts feed task towers after embedding and sequence processing. Blending uses a shared-bottom network with broader content coverage, including video, advertising, and live streaming. Its video branch takes fine-ranking scores as inputs but produces new predictions with its own parameters. Both architectures use Parameter Personalized Network (PPNet) modules from PEPNet to apply personalized prior information~\citep{chang2021pepnet}.

Figures~\ref{fig:legacy-models} and~\ref{fig:model-struct} use the same head numbers across models. Cons.~1--3 are sparse consumption heads and Cons.~4 is dense. Inter.~1 is the aggregate interaction head. The legacy blending model uses Cons.~1, 2, and~4 and Inter.~1. Fine ranking and the unified model also include Cons.~3 and the interaction sub-task heads numbered from Inter.~2 onward.

\input{figures/fig6_model_struct}

\ovt{} combines fine ranking's expert-and-gate structure with blending's broader input coverage (Figure~\ref{fig:model-struct}). It retains the PPNet connections and feature-augmentation layer from the original architecture. The design keeps task-specific capacity within a common network; target alignment and input masks determine how that capacity serves the different stages and content types. The comparisons in Section~\ref{subsec:offline} evaluate the resulting model as a whole, rather than attributing its performance to any one retained component.

\input{figures/fig6b_unified_model}

\subsubsection{Align Target Meaning Before Sharing Outputs}\label{subsec:obj-align}

When fine ranking and blending use different labeling rules for the same prediction target, the shared model adopts the fine ranker's label definition. The content scored by the video fine ranker accounts for most of the traffic in this feed.

We also align the exposures used to train each target. When one stage's training population includes the other's, we use the broader population. For Cons.~1, the fine ranker trained only on exposures of product-linked content. The shared model uses blending's population, which covers all content exposures. The label can still use a threshold specific to a content type. For Cons.~2 on live streams, the revised threshold changes which examples count as positive, so results under the two definitions cannot be compared directly (Appendix~\ref{subsec:app-live-completion}).

\FloatBarrier
\subsubsection{Make Feature Applicability Explicit}\label{subsec:feature-mask}\label{subsec:ablation}

Sharing a model across heterogeneous content does not make every feature meaningful for every example. Adding advertising and live-streaming features to the video-dominated model reduced video GAUC on several tasks. We introduced sample-type-aware feature masking to control this boundary: baseline feature groups remain enabled for every content type, while advertising and live-streaming groups are enabled only for their respective types. The same rules apply during training and inference, as shown in Figure~\ref{fig:model-struct}.

\begin{table}[!htbp]
\centering
\caption{Absolute GAUC differences in the isolated sample-type-aware feature-masking comparison. All three tasks use the GAUC definition in Appendix~\ref{subsec:app-ranking}.}\label{tab:ablation-mask}
\small
\begin{tabular}{lrrr}
\toprule
\rowcolor{TableHeader}
 & Cons.~2 & Inter.~1 & Cons.~3 \\
\midrule
GAUC gap with feature masking & $+0.024$ & $+0.0207$ & $+0.0225$ \\
\bottomrule
\end{tabular}
\end{table}

The isolated comparison in Table~\ref{tab:ablation-mask} shows positive GAUC differences on all three reported video tasks when masking is enabled. This supports explicit input isolation when sharing a predictor across heterogeneous types. It does not establish irrelevant-feature noise as the only cause of regression, or resolve differences in label distributions and training balance. The next comparison evaluates the full model on video and advertising.

\FloatBarrier
\Needspace{6\baselineskip}
\subsection{Evaluating the Shared Model}\label{sec:modeleval}

The evaluation asks whether the shared model retains the quality of the specialized predictors and whether its predictions improve online outcomes. These comparisons use their own baselines, following Section~\ref{subsec:metrics-convention}. The masking ablation above tests one mechanism; the comparisons below assess the complete model.

\subsubsection{Offline Quality on Video and Advertising}\label{subsec:offline}

We compare \ovt{} with the blending baseline on video and ads, and with the fine-ranking baseline on video. Each comparison uses the same evaluation split for both models. Sample counts range from hundreds of millions to billions. Table~\ref{tab:gauc-blend} uses the head numbers from Section~\ref{subsec:overture-baseline}. Appendix~\ref{subsec:app-ranking} defines the evaluation metrics.

\begin{table}[!htbp]
\centering
\caption{Offline quality of \ovt{} relative to each stage baseline. Entries are absolute metric differences (\ovt{} minus baseline). Binary heads use GAUC.}
\label{tab:gauc-blend}\label{tab:gauc-fine}
\small
\textbf{(a) Compared with the blending baseline}\par\smallskip
\begin{tabular}{lrrrr}
\toprule
\rowcolor{TableHeader}
Content type & Cons.~2 & Inter.~1 & Cons.~1 & Cons.~4 \\
\midrule
Video & $+0.0053$ & $+0.0036$ & $+0.0023$ & $+0.0042$ \\
Ad    & $+0.0232$ & $+0.0409$ & $-0.0002$ & $+0.0203$ \\
\bottomrule
\end{tabular}
\par\medskip
\textbf{(b) Compared with the fine-ranking baseline on video}\par\smallskip
\begin{tabular}{lrrrr}
\toprule
\rowcolor{TableHeader}
Content type & Cons.~2 & Inter.~1 & Cons.~3 & Cons.~4 \\
\midrule
Video & $+0.0002$ & $-0.0013$ & $+0.0001$ & $+0.0026$ \\
\bottomrule
\end{tabular}
\end{table}

Against the blending baseline, all four reported metrics improve on video. On ads, three improve and Cons.~1 falls by $0.0002$. The comparison with the fine-ranking baseline shows smaller changes on video, ranging from $-0.0013$ for Inter.~1 to $+0.0026$ for Cons.~4.

\FloatBarrier
\Needspace{6\baselineskip}
\subsubsection{Check Online Outcomes Alongside Offline Quality}\label{subsec:online-ab}

A scorer changes the content users see, so offline prediction quality is only part of its assessment. Table~\ref{tab:online-ab} reports the online A/B comparison of the fused model against its corresponding baseline. The reported metrics cover consumption, engagement, and product-detail-page clicks.

\begin{table}[!htbp]
\centering
\caption{Online A/B results of the fused model, relative to the baseline.}\label{tab:online-ab}
\small
\begin{tabular}{lr}
\toprule
\rowcolor{TableHeader}
Metric & Relative to baseline \\
\midrule
Consumption PV & $-0.97\%$ \\
\rowcolor{TableStripe}
Watch time & $+2.84\%$ \\
Interaction PV & $+0.81\%$ \\
\rowcolor{TableStripe}
Interaction UV & $+2.23\%$ \\
IPV & $+1.89\%$ \\
\rowcolor{TableStripe}
Effective value score & $+0.24\%$ \\
\bottomrule
\end{tabular}
\end{table}

Relative to the online baseline, the fused model increases watch time, interaction, and IPV while consumption PV falls by $0.97\%$. This is a trade-off between the number of consumed items and aggregate consumption or engagement, rather than a uniform gain on every metric.

Taken with the offline comparison, this experiment supports the shared scorer as a useful consolidation for the video feed. It does not show that every objective or content type benefits. That distinction matters when deciding which model regressions require further work before extending the design to another feed.

\FloatBarrier
\subsection{Verifying Agreement Before Reusing Predictions}\label{subsec:consistency}

Prediction quality and agreement between serving paths answer different questions. We compare the Top-$N$ overlap between fine ranking and blending before and after unification, retaining two scoring calls during this evaluation. Even after both paths adopt \ovt{}, differences in feature assembly can produce different scores. For request $p$, the Top-$N$ hit rate is
\begin{equation}
\mathrm{HR}@N(p) = \frac{1}{N}\sum_{x} \mathbb{1}\big[\mathrm{rank}_{\text{fine},p}(x) \le N \ \land\ \mathrm{rank}_{\text{blend},p}(x) \le N\big],
\label{eq:hr-topn}
\end{equation}
It measures overlap between the two Top-$N$ sets, averaged over requests separately for the baseline and experimental arms. Appendix~\ref{subsec:app-consistency} gives the matching and aggregation conventions.

\begin{table}[!htbp]
\centering
\caption{Top-N hit rates between the fine-ranking and blending stages, baseline vs.\ experiment. The last row gives the percentage-point changes reported in the original experiment records.}\label{tab:hr-topn}
\small
\begin{tabular}{lrrrr}
\toprule
\rowcolor{TableHeader}
 & Cons.~2 HR@1 & Cons.~2 HR@5 & Cons.~4 HR@1 & Cons.~4 HR@5 \\
\midrule
Baseline & 59.2\% & 71.1\% & 67.5\% & 77.5\% \\
Experiment & 69.0\% & 79.0\% & 70.6\% & 81.5\% \\
Reported delta & $\mathbf{+9.8}$pt & $\mathbf{+7.9}$pt & $\mathbf{+3.1}$pt & $\mathbf{+3.9}$pt \\
\bottomrule
\end{tabular}
\end{table}

For both Cons.~2 and Cons.~4, unification increased the overlap at $N=1$ and $N=5$. This supports the role of common data and parameters in bringing the two paths into closer agreement. It does not measure accuracy against user outcomes, and rank overlap alone does not establish that score magnitudes can be reused in fusion.

Pillar~1 therefore supplies a shared predictor with measured quality trade-offs and improved cross-stage agreement. The next decision is operational: can one invocation serve both stages? Pillar~2 tests score values and rankings on production candidates, then measures the online effect of removing the second call (Section~\ref{sec:onepoint}). Keeping these checks separate distinguishes a successful model consolidation from a successful serving merge.

\suppressfloats[t]

%% file: figures/fig1_offline_pipeline.tex
\begin{figure}[!htbp]
\centering
\includegraphics[width=\linewidth]{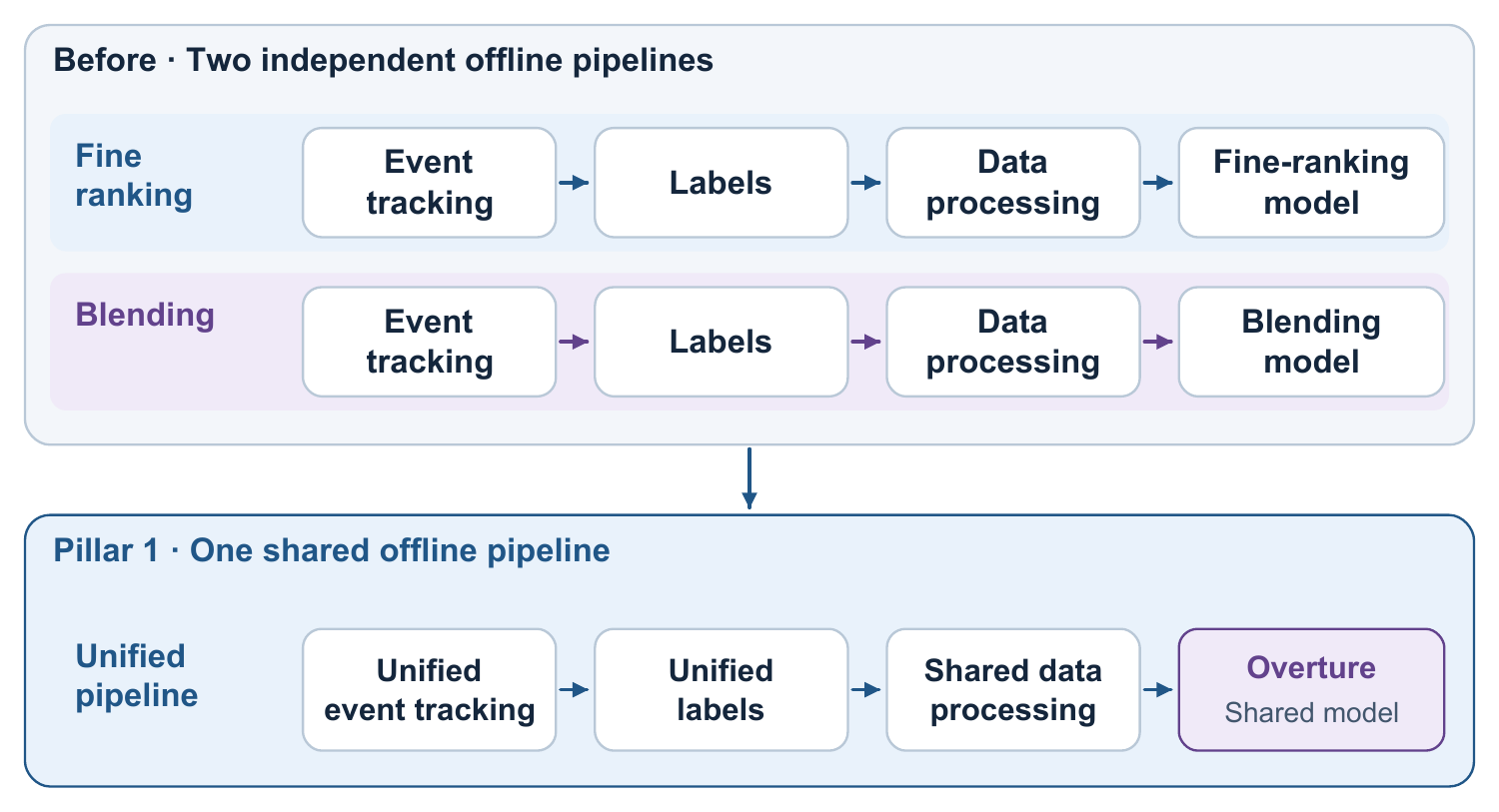}
\caption{Offline pipelines before and after Pillar~1. Fine ranking and blending each maintained their own event tracking, labels, data processing, and model. Pillar~1 combines these components into a shared pipeline that trains \ovt{}.}
\label{fig:offline-pipelines}
\end{figure}

%% file: figures/fig4_sample_pipeline.tex
\begin{figure}[!htbp]
\centering
\includegraphics[width=\linewidth]{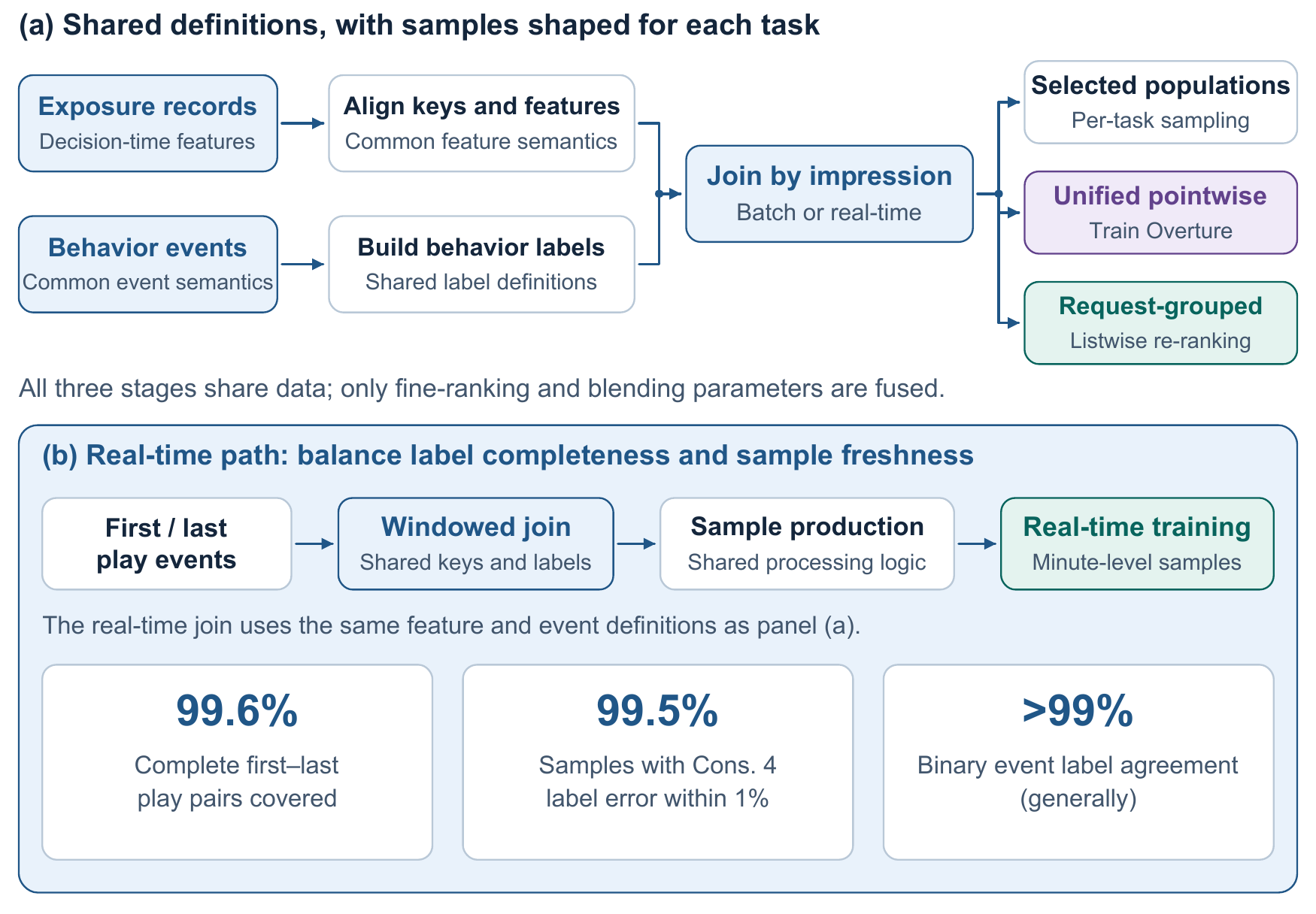}
\caption{Shared data definitions with task-specific training samples. (a) Common exposure records and behavior labels support selected training populations, pointwise samples, and request-grouped listwise samples. (b) Real-time sample production balances feedback coverage and freshness; the checks measure event-pair coverage, label accuracy for Cons.~4, and agreement on the audited binary event label (Section~\ref{subsec:odl}).}
\label{fig:sample-pipeline}
\end{figure}

%% file: figures/fig6_model_struct.tex
\begin{figure}[!htbp]
\centering
\includegraphics[width=\linewidth]{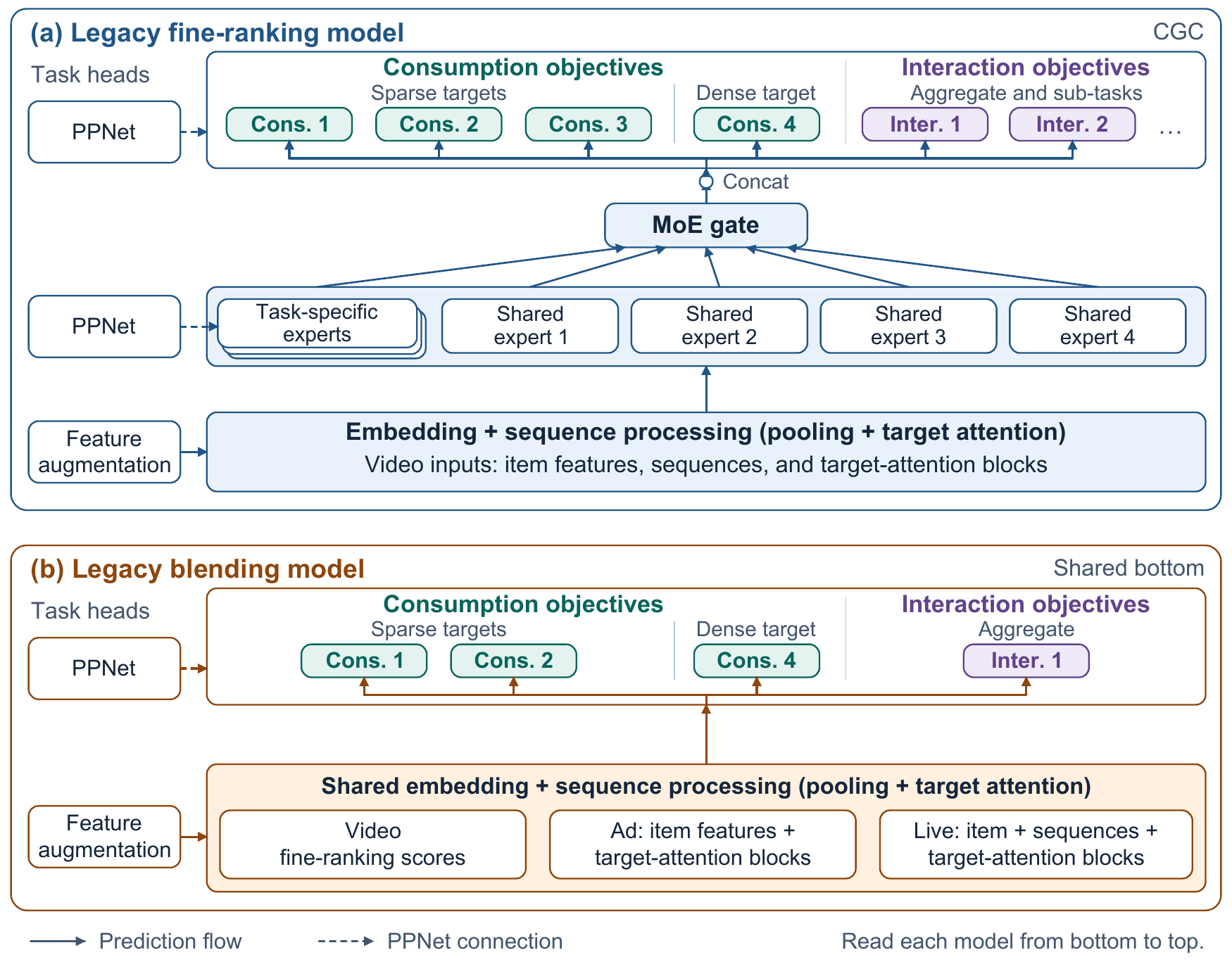}
\caption{Legacy models, read from bottom to top. (a) Fine ranking routes its experts through a gate to the task towers. (b) Blending feeds a shared representation directly to the towers and uses fine-ranking scores as video inputs. Cons.~3 and the sub-task heads from Inter.~2 onward appear only in panel (a). The original blending model also had a task tower outside the two groups shown. Solid arrows show prediction flow, and dashed arrows show PPNet connections (Parameter Personalized Network from PEPNet~\citep{chang2021pepnet}).}
\label{fig:legacy-models}
\end{figure}

%% file: figures/fig6b_unified_model.tex
\begin{figure}[!htbp]
\centering
\includegraphics[width=\linewidth]{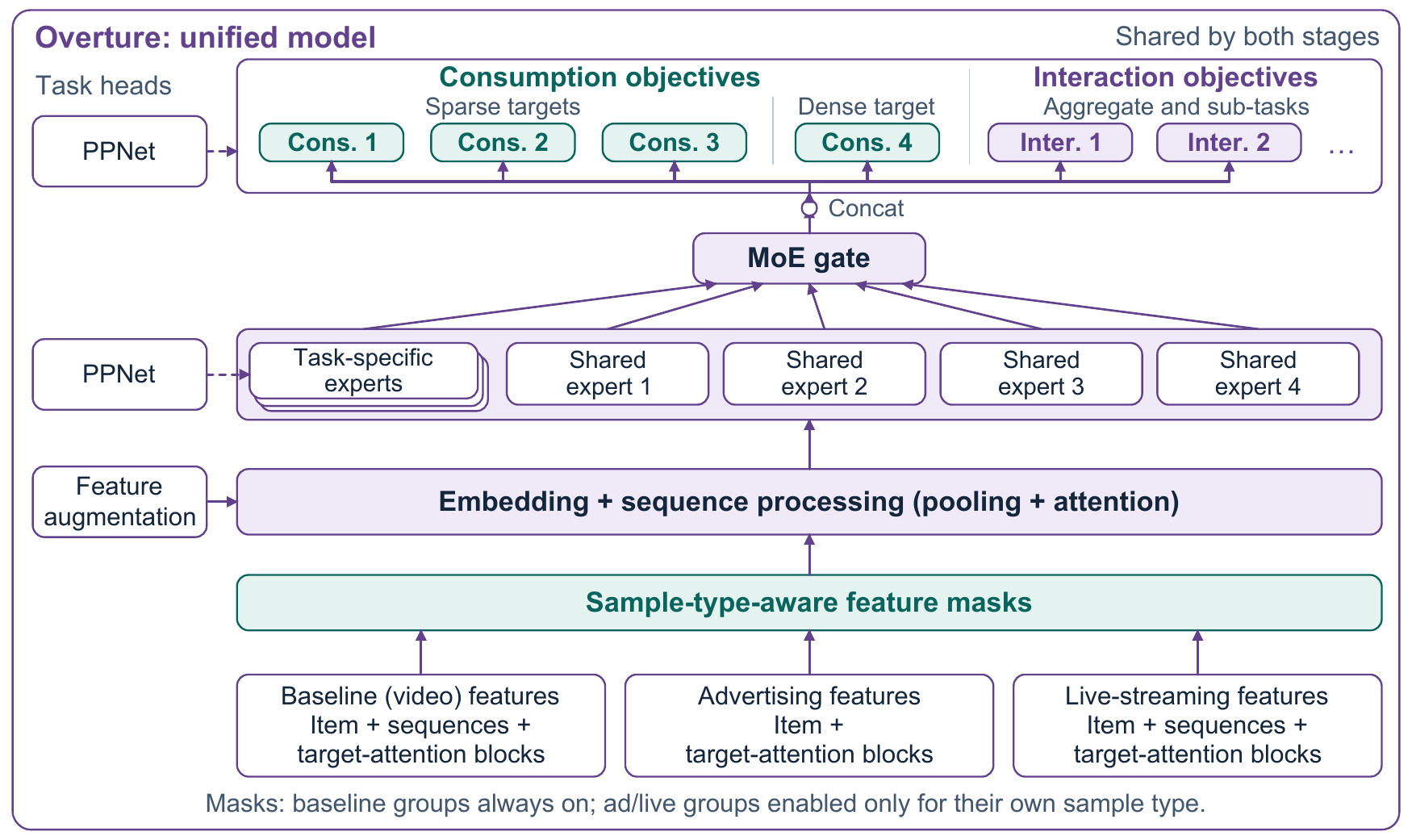}
\caption{The unified \ovt{} model shares experts and a gate across content types and ranking stages. Cons.~1 retains two outputs for the same target. Inter.~1 provides the aggregate prediction, alongside the sub-task predictions from Inter.~2 onward. Baseline features are enabled for all samples. Advertising and live-streaming features are enabled for their respective sample types. Section~\ref{subsec:obj-align} explains how the two stages share label definitions.}
\label{fig:model-struct}
\end{figure}

%% file: sections/02_pillar2.tex
\section{Pillar 2: Serving Consolidation and One-Pass Scoring}\label{sec:pillar2}

After model unification, fine ranking and blending still invoked \ovt{} separately. We redesigned orchestration and the request protocol, measured the incremental value of the second call, and consolidated inference. The shared interfaces and latency savings support the traffic-allocation mechanisms in Pillar~3 (Section~\ref{sec:pillar3}).

\subsection{Consolidating the Serving Architecture}\label{sec:arch}

The deployment had to support a shared inference call while preserving the distinct selection and fusion logic of the two stages. The serving changes addressed four sources of duplication.

The legacy serving path coupled scoring with field completion, so inference requests carried fields needed only by later stages. Simply putting the model in a common service would have left this overhead in place. We separated the two responsibilities and moved field completion closer to the stages that consume those fields. This reduced serving overhead before the scoring calls were merged and let us evaluate the call merge independently.

\subsubsection{Overhead in the Legacy Serving Path}\label{subsec:arch-challenge}

Pillar~1 introduced a shared model, but both deployments still used the legacy serving
frameworks. The algorithm and engineering teams reviewed the request path together,
from entry through scoring, blending, and re-ranking. They identified four sources of
overhead and implementation complexity (Table~\ref{tab:arch-pains}).

\begin{table}[!htbp]
\centering
\caption{Serving problems and the corresponding changes in
Section~\ref{subsec:arch-four}.}\label{tab:arch-pains}
\small
\begin{tabular}{L{0.16\linewidth} L{0.48\linewidth} L{0.26\linewidth}}
\toprule
\rowcolor{TableHeader}
Problem & Effect & Change \\
\midrule
Bloated payloads, slow codec &
  Redundant fields increased request and response sizes; the JSON codec
  became a bottleneck at high throughput &
  \textcircled{1}~payload reduction $+$ codec upgrade; \textcircled{4}~separate scoring
  and field-completion calls \\
\addlinespace
\rowcolor{TableStripe}
Duplicated service logic &
  Video ranking
  and re-ranking
  each maintained their own event tracking and business logic; some legacy businesses were
  not connected to the shared blending service &
  \textcircled{3}~service consolidation; \textcircled{2}~shared recall-source access \\
\addlinespace
Algorithm iteration blocked by engineering releases &
  Allocation-policy and sample-tracking changes required engineering code releases or configuration
  updates across several platforms &
  \textcircled{2}~DAG-based framework $+$ configuration consolidation $+$ separation of
  responsibilities \\
\addlinespace
\rowcolor{TableStripe}
Inconsistent field conventions, missing monitoring &
  Item tables for different businesses could use inconsistent field definitions;
  monitoring and logging were not shared &
  \textcircled{3}~unified field provenance $+$ tracking and monitoring upgrade;
  \textcircled{2}~additional logging \\
\bottomrule
\end{tabular}
\end{table}

The duplication consumed latency that we could otherwise use for allocation policies and a larger candidate pool. Engineering release dependencies also slowed experiments after the models had been unified. We first describe the four serving changes that addressed these problems, then evaluate the removal of the duplicate scoring call in Section~\ref{sec:onepoint}.

\subsubsection{Four Changes to the Serving Architecture}\label{subsec:arch-four}

Figure~\ref{fig:m1-arch} shows where the four changes fit into the serving path. Candidates carry prediction outputs to the next stage, while a separate call supplies any additional fields. The diagram also locates the final-rank trigger, whose policy and results provide the deployment case in Section~\ref{sec:lateintervene}.

\input{figures/fig7_m1_arch}

\paragraph{\textcircled{1}~Reducing payload size and upgrading the codec.}
We removed redundant fields from the protocol used to pass fine-ranking candidates to
blending. We also separated request-level tracking fields from per-item fields to avoid
reporting the same information repeatedly. Together, these changes reduced the number of
field keys by approximately $88.5\%$, from a few thousand to a few hundred. We upgraded
the interface's JSON codec to a faster version as well.
Table~\ref{tab:protocol} reports the combined effect of the protocol and codec changes.

\begin{table}[!htbp]
\centering
\caption{Payload reduction and codec upgrade: re-ranking candidates per request, field-key order of
magnitude, and mean interface response time. The original candidate count is $1\times$.
Response times use the legacy scheme as the baseline
(Section~\ref{subsec:metrics-convention}). The first two rows are measurements; the third
row ($10\times$ the original candidate count) is the \textbf{target/projection} of the long-term plan, not a
measurement.}\label{tab:protocol}
\small
\begin{tabular}{lccc}
\toprule
\rowcolor{TableHeader}
Scheme & \shortstack{Re-ranking candidates\\($\times$ baseline)} & Field-key count & Mean response time \\
\midrule
Legacy scheme & $1\times$ & a few thousand & baseline \\
Serving redesign & $1\times$ & a few hundred & ${\approx}-10\%$ \\
Long-term plan (\textbf{target}) & $10\times$ & a few thousand & on par \\
\bottomrule
\end{tabular}
\end{table}

The protocol contains both shared request fields and per-item fields, so the number of
keys grows with the candidate pool. After the redesign, the $1\times$ pool requires only
a few hundred keys. The projected count for the larger pool is approximately
\emph{shared request fields $+$ (pool size) $\times$ per-item field count}.
Reducing the per-item field count limits how quickly the payload grows. Even with ten
times as many candidates, the projected total stays in the same order of magnitude as
the legacy field count.

The third row is a capacity target: a $10\times$ pool with a field count of the same
order as the legacy protocol and comparable interface latency. We have not yet validated
that latency at tenfold production scale. The measured
$1\times$ reduction motivates the target; Section~\ref{subsec:rt-budget} reports the latency measured in the online test with more re-ranking candidates.
The exposure-share guardrail guided our choice of roughly $8\times$ for full rollout (Section~\ref{subsec:p3-pool-size}).
To keep redundant fields from accumulating again, we added a release check:
\emph{every new protocol field must identify its consumer before it can be added}.

\paragraph{\textcircled{2}~Decoupling configuration changes from engineering releases.}
We migrated orchestration to a DAG-based framework with a main graph $+$ sub-graphs.
The pipeline now consists of operators whose independent work can run concurrently.
We also consolidated configuration onto one platform with approval, change tracking,
staged rollout, and monitoring.
We added missing request, debug, and log-service records and established shared monitoring.
Recall sources for the follow feed, short-form drama, and topics now connect to the same
blending and re-ranking framework, allowing them to reuse its capabilities.

We also clarified which team owns each change. Algorithm teams configure allocation policies and sample tracking through the algorithm framework; engineering teams handle business integration and service reliability. Experiments with allocation policies can now run through configuration changes, allowing the Pillar~3 policies to be tested in parallel.

\paragraph{\textcircled{3}~Sharing recall, fields, and monitoring across services.}
We consolidated video ranking and re-ranking in four areas.
\emph{Recall:} the video feed and follow feed now share a recall backend, with source paths
and weights selected through configuration.
\emph{Field completion:} key item fields for all businesses are populated centrally in the
shared service, removing differences caused by the underlying tables.
\emph{Value accounting:} a new logging channel supports analysis and alignment with the
global value-allocation module.
\emph{Monitoring:} services report events to a channel for asynchronous online aggregation,
replacing separate in-service metric calculations and enabling analysis over longer windows.

\paragraph{\textcircled{4}~Separating scoring from field completion.}
We added a field-completion endpoint to the ranking service and separated it from the
scoring call. Each stage can now request the fields it needs without carrying the full
field set through every invocation. The scoring validation in Section~\ref{sec:onepoint}
supported this split: downstream stages could reuse existing predictions while requesting
additional fields independently.

The resulting serving path has a common entry point, configuration system, and monitoring. Pillar~3 uses these interfaces to configure guaranteed-delivery channels and the type-pinning generator.

\subsubsection{Monitoring Before Traffic Ramp-Up}\label{subsec:monitor-first}

Because the redesign spans all serving scenarios and affects tens of millions of users, we required shared monitoring and logging before increasing traffic. We monitored scores, candidate sets, and rankings alongside end-to-end metrics so that a regression could be traced to the stage where it arose.

These shared observability capabilities supported the staged migration and acceptance checks described in Section~\ref{subsec:release-order}. They were required before the revised data, models, or allocation policies could receive more traffic.

\subsection{One-Pass Scoring}\label{sec:onepoint}

\subsubsection{Comparing the Two Scoring Paths}\label{subsec:equivalence}

A typical blending request receives dozens of video cards from fine ranking and only a handful of live-streaming and advertising cards. Blending nevertheless scores the full batch. After Pillar~1, both paths used the shared model, but each still assembled a request and invoked inference independently. We measured how much those two production scoring paths of the new model differed on the same traffic.

\paragraph{Replay design.} We replayed the same candidate sets through the production fine-ranking and blending scoring paths, with one invocation per path. We drew the
candidates from one day of production exposure logs so that both passes were evaluated
on traffic from the deployed system. The validation covers five objectives---two on the
consumption side and three on the interaction side. All five objectives produce scores in $[0,1]$. RMSE measures differences in score magnitude, and NDCG measures ranking consistency (Table~\ref{tab:equivalence}).
For NDCG, blending scores provide the reference for evaluating the order induced by fine-ranking scores. The evaluation covers the complete blending-stage candidate set, with no Top-$K$ truncation (Appendix~\ref{subsec:app-consistency}).

\begin{table}[!htbp]
\centering
\caption{Equivalence between the two former scoring passes on the same production
candidates: RMSE (score differences) and NDCG (ranking consistency) over five
objectives, each with scores in $[0,1]$. RMSE is on this original score scale. NDCG uses blending scores as the reference over the full blending candidate set, without Top-$K$ truncation.}\label{tab:equivalence}
\small
\begin{tabular}{lrrrrr}
\toprule
\rowcolor{TableHeader}
Metric & Consumption 1 & Consumption 2 & Interaction 1 & Interaction 2 & Interaction 3 \\
\midrule
RMSE & $1.241\,\mathrm{e}{-2}$ & $1.18\,\mathrm{e}{-2}$ & $6.2\,\mathrm{e}{-6}$ & $5.9\,\mathrm{e}{-6}$ & $8.96\,\mathrm{e}{-5}$ \\
NDCG & 0.9987 & 0.9985 & 0.9985 & 0.9986 & 0.9976 \\
\bottomrule
\end{tabular}
\end{table}

\paragraph{Replay results.} NDCG exceeded $0.997$ for all five objectives. Together with the RMSE values, this justified an online test of removing the second call for the traffic covered by the replay. Pillar~1 had already unified the training pipeline; the remaining duplicate work was online feature handling, request transmission, and inference.

Both replay metrics matter because the stages use predictions in different ways. Fine ranking selects candidates by order, which NDCG compares. Blending also uses score magnitudes in its fusion formula, so we check their differences with RMSE. Replay establishes how closely the paths agree on a fixed set of candidates. The online merge experiment then measures the effect of reusing predictions on response time and business metrics.
\subsubsection{The Merge Decision and Its Measured Gain}\label{subsec:merge}

We deployed \ovt{} once and reused its outputs for fine-ranking selection and blending fusion. In the scoring-merge experiment, end-to-end response time fell by $9$\,ms and core metrics stayed flat. Section~\ref{subsec:p2-perf} reports the separate $31$\,ms saving from rolling out the serving architecture. The merge completed the call-chain split described in Section~\ref{subsec:arch-four}.

The stages still use those outputs differently. Fine ranking selects candidates to forward, blending combines scores across sources, and the page generator determines the displayed order. Reusing predictions does not make an upstream rank the final rank. Policies that depend on where an item appears therefore need a separate change; Section~\ref{sec:lateintervene} explains this using dynamic card insertion.

\subsubsection{Conditions for Merging Adjacent Scorers}\label{subsec:merge-conditions}

Four checks guided our decision to merge these scoring stages. They also provide a
starting point for evaluating a similar merge in another cascade:

\begin{enumerate}
  \item \textbf{Compatible prediction tasks.} The two stages are predictors of the same type
    (both pointwise), evaluate a substantial overlap of candidates, and produce compatible
    prediction targets. The shared scorer must also cover candidates that enter only at the
    later stage; their presence does not require re-evaluating the overlapping items.
  \item \textbf{Measured scoring agreement.} Replay on production traffic must establish
    acceptable agreement in both score values (RMSE) and ranking (NDCG). Sharing an
    architecture or parameter set alone does not establish serving equivalence.
  \item \textbf{Separable stage-specific logic.} Business rules and position-dependent
    policies can run as separate steps after scoring, without requiring a second model
    invocation. Section~\ref{sec:lateintervene} shows how we moved position-dependent
    decisions to the point where the served ranking is available.
  \item \textbf{Shared data definitions.} Samples and features must use consistent
    definitions before the merge (Pillar~1). A shared model alone does not resolve
    inconsistencies in the data used by its two serving paths.
\end{enumerate}

A merge needs the same checks when adjacent stages use different information or objectives. Pre-ranking, for example, handles a much larger pool and may have different cost constraints and training objectives from fine ranking. Distillation or joint optimization may be more suitable there. We did not evaluate that boundary, so these results leave its suitability for merging unresolved.

\subsection{Serving Results}\label{sec:pillar2eval}\label{subsec:p2-perf}\label{subsec:p2-budget}

Merging the two scoring calls reduced end-to-end response time by $9$\,ms, with core business metrics holding steady (Section~\ref{subsec:merge}). When we rolled out the Pillar~2 serving architecture, mean end-to-end response time at peak traffic fell by $31$\,ms. This figure excludes the saving from the scoring merge. P99 fell by $61$\,ms and P99.9 by $70$\,ms (Appendix~\ref{subsec:app-serving}). The larger reductions in the tail are consistent with lower protocol and service-call overhead as requests grow in size. The failure rate fell from $0.06\%$ to $0.0\%$ at the reported precision, and the empty-result rate fell from $0.11\%$ to $0.04\%$.

The business gains were observed in a separate A/B test of dynamic card insertion. We used each item's final display position to determine when to request more content. Consumption PV rose by $4.02\%$, watch time by $0.20\%$, and effective value score by $5.57\%$. Our main explanation for the PV gain is that the new trigger better matched each user's progress through the feed. Section~\ref{sec:lateintervene} examines the results by traffic segment.

The latency savings gave us room to forward more candidates from fine ranking to re-ranking. We first tested how a larger pool affected consumption under the allocation rules then in use.

\subsection{Re-ranking More Candidates Under the Original Allocation Rules}\label{subsec:expansion-only}

During Pillar~2 we kept the original allocation rules and used the unified scorer throughout. We sent $4\times$, $8\times$, or $10\times$ as many candidates to re-ranking per request as in the $1\times$ control. With the original fusion weights, consumption PV fell below the control at all three sizes. The effective value score peaked at $8\times$ among the three tiers, while watch time exceeded the control only at $10\times$ (Table~\ref{tab:p2-pool-size}).

\begin{table}[!htbp]
\centering
\caption{Pillar~2 results by number of re-ranking candidates per request. All metric changes are relative to the Pillar~2 $1\times$ pool with the original fusion weights.}
\label{tab:p2-pool-size}
\small
\begin{tabular}{llrrr}
\toprule
\rowcolor{TableHeader}
\shortstack[l]{Re-ranking candidates\\($\times$ baseline)} & Fusion weights & Consumption PV & Watch time & \shortstack[r]{Effective\\value score} \\
\midrule
$4\times$ & Original & $-0.83\%$ & $-4.09\%$ & $+1.74\%$ \\
\rowcolor{TableStripe}
$8\times$ & Original & $-10.28\%$ & $-1.41\%$ & $+3.28\%$ \\
$10\times$ & Original & $-11.97\%$ & $+0.69\%$ & $+1.25\%$ \\
\midrule
\rowcolor{TableStripe}
$4\times$ & Reweighted & $-0.73\%$ & $+0.95\%$ & $+6.96\%$ \\
\bottomrule
\end{tabular}
\end{table}
\FloatBarrier

At $4\times$, rebalancing the fusion weights changed the watch-time result from $-4.09\%$ to $+0.95\%$ relative to the same $1\times$ control. After reweighting, consumption PV was $-0.73\%$ and effective value score was $+6.96\%$ against that control. The improvement after reweighting suggests that fusion weights tuned for the original pool can limit the benefit of forwarding more candidates. Section~\ref{subsec:local-optimum} discusses this interpretation and the effects the experiment does not separate.

When Pillar~3 introduced new allocation rules, we varied the number of re-ranking candidates again and used the exposure share of a card subtype to choose the rollout size (Section~\ref{subsec:p3-pool-size}).

%% file: figures/fig7_m1_arch.tex
\begin{figure}[!htbp]
\centering
\includegraphics[width=\linewidth]{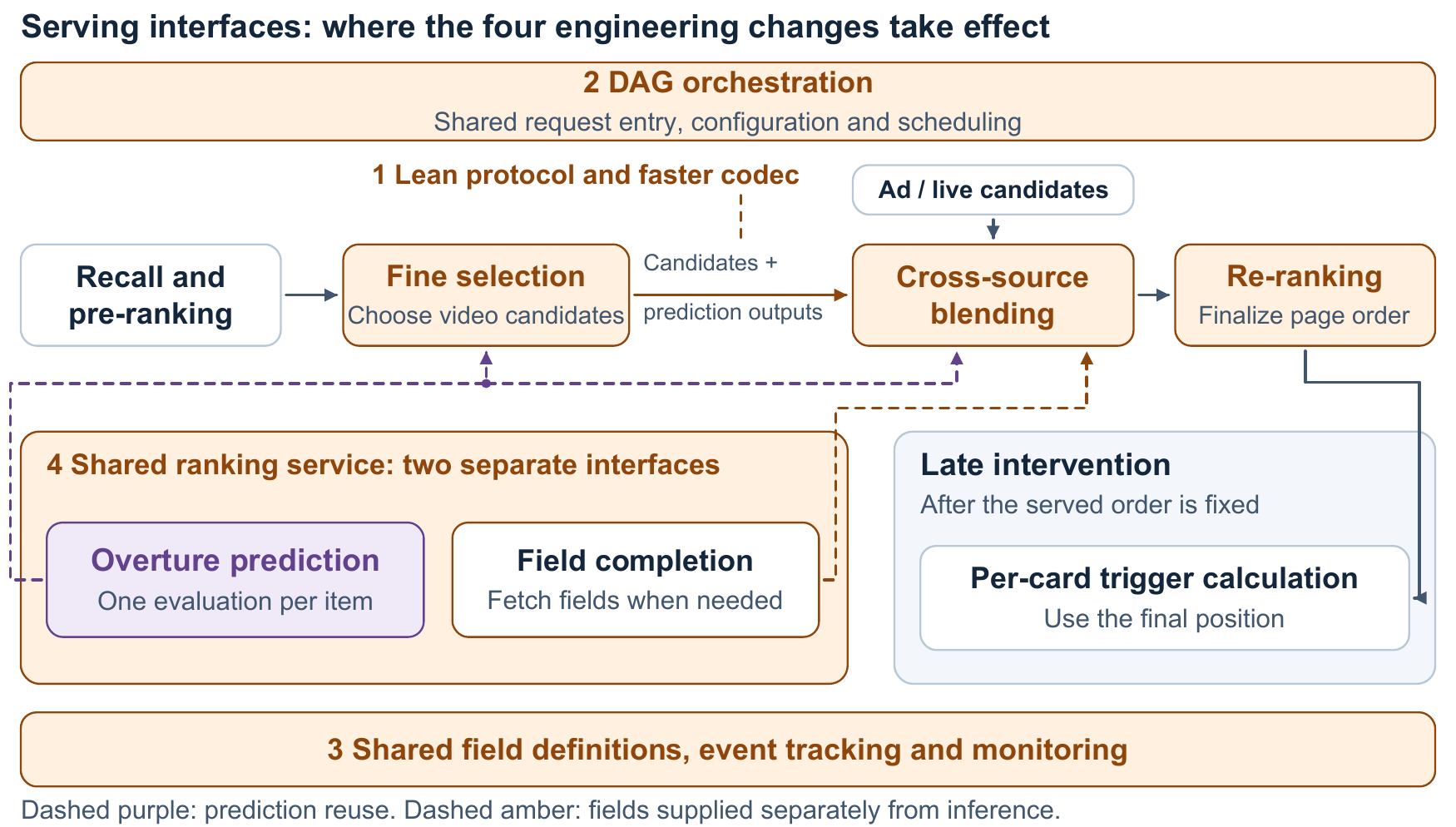}
\caption{Serving interfaces after Pillar~2. Callouts 1--4 match the four changes in Section~\ref{subsec:arch-four}. Candidates carry reusable predictions across the fine-ranking/blending boundary. Dashed purple lines supply predictions, while dashed orange lines supply fields through a separate interface. The final-rank trigger marks the execution point used by the position-dependent policy discussed in Section~\ref{sec:lateintervene}.}
\label{fig:m1-arch}
\end{figure}

%% file: sections/03_pillar3.tex
\section{Pillar 3: Allocating Traffic and Scaling Re-ranking to Hundreds of Candidates}\label{sec:pillar3}

The shared serving interfaces and latency savings support more flexible allocation of heterogeneous content. We introduced configurable candidate-selection channels, allowed candidates to compete within required slot types, and scaled re-ranking to hundreds of candidates per request, roughly $8\times$ the original count. This chapter first defines the allocation rules, then explains their adaptation to heuristic and generative sequence construction. It next examines the serving cost of a larger candidate pool and reports both the joint experiment and the trial that determined how many candidates to forward at rollout.

We use \emph{traffic allocation} to describe how the system assigns exposure opportunities across content types under business objectives and page-level constraints. UniBoost studies traffic allocation through value alignment and score adjustments~\citep{fan2026uniboost}, while MIREC separates exposure allocation across requests from the arrangement of heterogeneous items within a request~\citep{xu2023mirec}. This pillar focuses on channel-specific candidate selection, slot assignment, and how to assemble pages from more candidates per request.

\subsection{Allocating Exposure Across Content Types}\label{sec:distribution}

\subsubsection{Allocation Constraints and Candidate Supply}\label{subsec:m2-challenge}

The Pillar~2 serving architecture rollout saved $31$\,ms and provided a common configuration interface. We used these to address three constraints on allocating exposure across content types:

\Needspace{6\baselineskip}
\begin{enumerate}
  \item \textbf{Content types need different selection objectives.} Short-form drama, image--text posts, and other content types have different engagement patterns and business priorities. For example, drama prioritizes watch time, while product-linked content prioritizes IPV. A single selection objective cannot express these differences. Live streams and ads can receive little traffic in a video feed when ranked solely by its dominant video objective, so they may need explicit traffic support. We refer to such items as \emph{content receiving traffic support}; UniBoost discusses value alignment and explicit score adjustments for traffic allocation~\citep{fan2026uniboost}. The legacy pipeline supported guaranteed delivery only for content receiving traffic support; supporting other types required separate pipelines that were difficult to adapt across feeds through configuration.
  \item \textbf{Fixed cards limit diversity.} Slot-pinning reserved a slot for a particular card, leaving the generator fewer ways to satisfy delivery requirements and diversity constraints together.
  \item \textbf{Candidate supply is limited.} The re-ranking candidate set contained only a
    few dozen items---the $1\times$ pool of Section~\ref{subsec:metrics-convention}---leaving
    few alternatives for meeting business objectives and user preferences together.
\end{enumerate}

We addressed the constraints in that order. Guaranteed-delivery channels let each business specify its objective (Section~\ref{subsec:guaranteed-channel}). Type-pinning preserves the delivery requirement but gives the generator a choice of cards for the slot (Section~\ref{subsec:type-pinning}). Forwarding more candidates gives the generator more eligible items for each slot (Section~\ref{sec:expansion}). Table~\ref{tab:m2-challenge-map} shows where each change runs.

For example, a short-form drama channel can rank by watch time, while a channel for product-linked content can rank by item-page views. The page generator combines these channel results with other channels and organic candidates. When a slot requires only a content type, the generator can choose another eligible card if its first choice violates a diversity rule. When the business explicitly requires a particular card, that card remains fixed as in the legacy path.

\begin{table}[!htbp]
\centering
\caption{Allocation constraints, the changes that address them, and their positions in the pipeline.}
\label{tab:m2-challenge-map}
\small
\begin{tabular}{L{0.16\linewidth}L{0.18\linewidth}L{0.44\linewidth}L{0.10\linewidth}}
\toprule
\rowcolor{TableHeader}
Challenge & Change & Pipeline integration & Section \\
\midrule
Different business objectives & Business-specific guaranteed-delivery channels & Fine ranking produces separate channel orders (e.g., cold-start, short-form drama, live streaming); re-ranking fills slots by channel priority, then uses organic candidates for remaining slots & \ref{subsec:guaranteed-channel} \\
Fixed-card constraints & Type-based slot assignment & Type-pinning after the global value-allocation module in blending;
re-ranking runs per-slot beam search over type-partitioned candidate sets, with diversification split into two steps & \ref{subsec:generator} \\
Limited candidate supply & Forward more candidates to re-ranking & Lightweight fine-ranking diversification and parallel sequence generation control latency as the downstream pool grows from $1\times$ to roughly $8\times$ & \ref{sec:expansion} \\
\bottomrule
\end{tabular}
\end{table}

Figure~\ref{fig:m2-framework} follows the larger candidate pool from fine ranking to page selection and shows the peak-mean latency associated with the changes.

\input{figures/fig2a_m2_framework}

\subsubsection{Business-Specific Guaranteed-Delivery Channels}\label{subsec:guaranteed-channel}

Alongside the organic path, we introduced configurable guaranteed-delivery channels after fine-ranking fusion. Cold-start, short-form drama, and live streaming are examples of the delivery needs they support. Each channel defines how to select and arrange its candidates:

\Needspace{5\baselineskip}
\begin{itemize}
  \item \textbf{Channel-specific ranking formula.} Each channel selects candidates using its own configured score, with the fine-ranking fusion score as the default. Teams can therefore choose a ranking objective for their channel without changing the formulas used by other channels.
  \item \textbf{Independent diversity rules.} Each rule caps the number of items sharing an attribute, such as account or category. Rules run together, each with its own counter. They change candidate order without dropping candidates.
  \item \textbf{Priority merging and fallback.} The generator fills slots from channel results in guaranteed-delivery priority order, then fills remaining slots with organic candidates.
\end{itemize}

Teams can support a new delivery requirement by configuring the channel's objective, diversity rules, and priority, without building a separate pipeline for each feed. These configurations use the shared interfaces and team responsibilities established in Pillar~2 (Section~\ref{subsec:arch-four}).

Figure~\ref{fig:guaranteed-channel} shows the organic path alongside the cold-start, short-form drama, and live-streaming examples. Their channel commitments are merged by priority, and organic candidates fill the unclaimed slots.

\input{figures/fig8_guaranteed_channel}

Channel configuration determines each business's selection objective and priority. The legacy generator then assigned a specific selected card to each guaranteed-delivery slot. We next change this last step: for type-based guarantees, the generator reserves the type and chooses the card during search. Explicit requirements to pin a particular card remain in place.

\subsubsection{From Slot-Pinning to Type-Pinning}\label{subsec:type-pinning}

The legacy generator reserved a slot by fixing a particular card to it and excluding that
slot from search. As delivery requirements grew, these fixed choices made it harder to
satisfy page-level diversity rules. We changed the reservation from a specific card to a
content type: \textbf{reserve the type, then let eligible cards compete for the slot}.
The generator can now choose an alternative when one card conflicts with the selected
prefix, while preserving the required content type. Explicit business requirements to
pin a particular card still use the legacy behavior.

Table~\ref{tab:slot-diff} contrasts the old and new slot handling.

\begin{table}[!htbp]
\centering
\caption{Old vs.\ new slot handling in the re-ranking generator.}
\label{tab:slot-diff}
\small
\begin{tabular}{L{0.20\linewidth}L{0.33\linewidth}L{0.33\linewidth}}
\toprule
\rowcolor{TableHeader}
Slot type & Legacy scheme & New scheme \\
\midrule
Business-pinned card & A specific card is fixed to the slot; no competition & A specific card is fixed to the slot; no competition \\
Guaranteed-delivery category (ads, content receiving traffic support, image--text, etc.) & A specific card is fixed to the slot; no competition & Only the type is fixed; eligible cards compete for the slot \\
Unpinned slot & Search over all candidates, filling in after skipping pinned slots & Full competition over the generic candidate set (excluding already-pinned and already-selected cards) \\
\bottomrule
\end{tabular}
\end{table}

Type-pinning specifies which content may fill a slot; the sequence generator decides which eligible card to select. This separates the delivery requirement from the method used to construct the page. The following section describes how these requirements apply to heuristic and generative sequence construction.

\FloatBarrier
\subsection{Adapting Sequence Generators}\label{subsec:generator-adaptation}

Allocation rules define the required content types and any fixed-card commitments. Sequence generators use those rules to construct candidate pages, which are then passed to page evaluation. This separation lets the serving framework accommodate different generation methods while retaining explicit delivery requirements. We first describe the existing heuristic implementation, then explain how the same allocation rules can be applied during autoregressive generation. The heuristic search-cost analysis is specific to the former.

\subsubsection{Adapting Heuristic Sequence Generation}\label{subsec:generator}

Our heuristic generator uses beam search to construct sequences from stored pointwise predictions, slot rules, and diversity penalties. We adapted it for type-pinning through two changes:

\begin{itemize}
  \item \textbf{Beam search over type-partitioned candidate sets.} The generator processes the page from its first slot. A type-pinned or free slot branches over its eligible candidates; a business-pinned or order-preserving slot appends its specified card without competition. Thus a fixed-card requirement remains deterministic even though the same loop processes all slot classes.
  \item \textbf{Diversification decoupled from slot-pinning.} Type-related diversification is completed before type-pinning; the remaining diversity constraints are checked dynamically, per slot, against the ranked prefix inside the beam search, raising the diversity-constraint satisfaction rate.
\end{itemize}

\Needspace{4\baselineskip}
Figure~\ref{fig:beamsearch} traces an advertising slot through both designs. Its lower panel connects prefix-specific feasibility checks to valid extensions, penalty-based fallback, and top-$B$ pruning. Algorithm~\ref{alg:beamsearch} gives the corresponding branches and exclusion sets.

\input{figures/fig9_beamsearch}

\paragraph{Candidate sets and search rules.}
Let $\mathcal{Q} = \{c_1, \dots, c_N\}$ be the candidate set received by blending and re-ranking. The output sequence has length $L$, the number of cards on a page. Its configured value is single-digit and independent of the candidate-pool size $N$. Let $S_i = (c_{\pi_1}, \dots, c_{\pi_i})$ denote the selected prefix, and $H$ the items already exposed in the current session, used to check diversity across requests. Three configuration tables define the slot rules and assign each position $i$ to one of four classes:
\begin{equation}
\mathrm{slot}(i) \in \{\mathrm{fix}(j) \mid \mathrm{type}(t) \mid \mathrm{order}(j) \mid \mathrm{free}\}.
\label{eq:slot}
\end{equation}
Table~\ref{tab:slot-types} gives the expansion set $\mathrm{Cand}(i, S_{i-1})$ and the scoring for each slot class, where $\mathrm{Valid}_{\mathcal{R}}(\cdot \mid S_{i-1}, H)$ is the feasibility filter under the diversity rule set $\mathcal{R}$, and $\mathrm{pen}(c) \in [0,1]$ is the violation penalty weight.
Candidate fusion scores satisfy $s(c)\ge0$. The soft-fallback score $s(c)(1-\mathrm{pen}(c))$ therefore lies in $[0,s(c)]$, so the penalty cannot increase a candidate's score.

\begin{table}[!htbp]
\centering
\caption{Expansion sets and slot scores for the four slot classes of Eq.~\eqref{eq:slot}. $\mathcal{F}$ and $\mathcal{O}$ reserve cards for pinned and order-preserving slots; $\mathrm{Ex}$ contains special candidates excluded from organic competition; and $\mathcal{Q}_t$ contains candidates of type $t$. The prefix before slot $i$ is $S_{i-1}$. Fallbacks apply in soft mode and retain all reservation and duplicate exclusions.}
\label{tab:slot-types}
\small
\begin{tabular}{L{0.16\linewidth}L{0.38\linewidth}L{0.36\linewidth}}
\toprule
\rowcolor{TableHeader}
Slot class & Expansion set $\mathrm{Cand}(i, S_{i-1})$ & Slot score \\
\midrule
$\mathrm{fix}(j)$ (business-pinned) & Singleton $\{c_j\}$ (append without competition) & $s(c_j)$ \\
\rowcolor{TableStripe}
$\mathrm{type}(t)$ (guaranteed-delivery type) & $\{c \in \mathrm{Valid}_{\mathcal{R}} \cap \mathcal{Q}_t\} \setminus (\mathcal{F} \cup \mathcal{O} \cup S_{i-1})$ & $s(c)$; in soft mode, if no valid candidate remains, use the same type set with only the diversity filter relaxed and score $s(c)\,(1-\mathrm{pen}(c))$ \\
$\mathrm{order}(j)$ (order-preserving) & Singleton $\{c_j\}$ (original relative order preserved) & $s(c_j)$ \\
\rowcolor{TableStripe}
$\mathrm{free}$ (unpinned) & $\{c \in \mathrm{Valid}_{\mathcal{R}}\} \setminus (\mathcal{F} \cup \mathcal{O} \cup \mathrm{Ex} \cup S_{i-1})$ & $s(c)$; in soft mode, if the set is empty or lacks a regular video card, relax the diversity filter on the free candidate set and score $s(c)\,(1-\mathrm{pen}(c))$ \\
\bottomrule
\end{tabular}
\end{table}

The heuristic generation score is the sum of its slot scores
\begin{equation}
G(S_L) = \sum_{i=1}^{L} v_i,
\label{eq:seq-score}
\end{equation}
and after each round, we retain the top-$B$ beams in descending order of $G$. This score guides candidate-sequence generation; it is distinct from the page value $V$ in Eq.~\eqref{eq:rerank-opt}. The retained sequences still undergo separate page evaluation, and beam search does not guarantee the maximizer of $V$. Algorithm~\ref{alg:beamsearch} gives the generation procedure. Its input rules must be consistent: a card cannot be reserved for more than one slot, and reserved cards must be available in the candidate set. Resolving conflicting reservations is outside this search procedure.

\begin{algorithm}[t]
\caption{Heuristic sequence generation with type-partitioned beam search}
\label{alg:beamsearch}
\small
\begin{algorithmic}[1]
\Require candidate set $\mathcal{Q}$ with stored prediction vectors $\hat{\mathbf{y}}(c)$, session history $H$, output length $L$, beam width $B$, slot rules, fusion formula $\mathit{formula}$ producing $s(c)\ge0$, rule set $\mathcal{R}$, penalty weights $\mathrm{pen}(c)\in[0,1]$
\Ensure candidate sequence set $\mathit{Seqs}$
\State \textbf{for} $c \in \mathcal{Q}$:\ $s(c) \gets \mathrm{eval}(\mathit{formula},\,\hat{\mathbf{y}}(c))$ \Comment{combine stored predictions; no model call}
\State $\mathit{beams} \gets \{\text{empty prefix}\}$
\State \textbf{for} $i = 1, \dots, \min(L,N)$:
\State \quad $\mathit{cand} \gets \emptyset$
\State \quad \textbf{for each} $\mathit{beam} \in \mathit{beams}$:
\State \quad\quad $\mathit{Hist} \gets$ ranked prefix of $\mathit{beam}$ $\cup\ H$ \Comment{check diversity constraints against the ranked prefix}
\State \quad\quad \textbf{switch} $\mathrm{slot}(i)$:
\State \quad\quad\quad $\mathrm{fix}(j)$:\ \ $\mathit{cand} \gets \mathit{cand} \cup \mathrm{extend}(\mathit{beam},\, c_j,\, s(c_j))$
\State \quad\quad\quad $\mathrm{order}(j)$:\ \ \textbf{if} $c_j \notin \mathit{beam}$:\ $\mathit{cand} \gets \mathit{cand} \cup \mathrm{extend}(\mathit{beam},\, c_j,\, s(c_j))$
\State \quad\quad\quad $\mathrm{type}(t)$:\ \ $\mathcal{A}_i \gets \mathrm{Valid}_{\mathcal{R}}\big(\mathcal{Q}_t \setminus (\mathcal{F} \cup \mathcal{O} \cup \mathit{beam}),\ \mathit{Hist}\big)$
\State \quad\quad\quad\quad \textbf{if} $\mathrm{hard}(\mathcal{R})$ \textbf{or} $\mathcal{A}_i \neq \emptyset$:
\State \quad\quad\quad\quad\quad \textbf{for} $c \in \mathcal{A}_i$:\ $\mathit{cand} \gets \mathit{cand} \cup \mathrm{extend}(\mathit{beam},\, c,\, s(c))$
\State \quad\quad\quad\quad \textbf{else}: \Comment{soft fallback: relax diversity, retain the type and exclusions}
\State \quad\quad\quad\quad\quad \textbf{for} $c \in \mathcal{Q}_t \setminus (\mathcal{F} \cup \mathcal{O} \cup \mathit{beam})$:
\State \quad\quad\quad\quad\quad\quad $\mathit{cand} \gets \mathit{cand} \cup \mathrm{extend}(\mathit{beam},\, c,\, s(c)\,(1 - \mathrm{pen}(c)))$
\State \quad\quad\quad $\mathrm{free}$:\ \ $\mathcal{A}_i \gets \mathrm{Valid}_{\mathcal{R}}\big(\mathcal{Q} \setminus (\mathcal{F} \cup \mathcal{O} \cup \mathrm{Ex} \cup \mathit{beam}),\ \mathit{Hist}\big)$
\State \quad\quad\quad\quad \textbf{if} $\mathrm{hard}(\mathcal{R})$ \textbf{or} ($\mathcal{A}_i \neq \emptyset$ \textbf{and} $\mathcal{A}_i$ contains a regular video card):
\State \quad\quad\quad\quad\quad \textbf{for} $c \in \mathcal{A}_i$:\ $\mathit{cand} \gets \mathit{cand} \cup \mathrm{extend}(\mathit{beam},\, c,\, s(c))$
\State \quad\quad\quad\quad \textbf{else}:
\State \quad\quad\quad\quad\quad \textbf{for} $c \in \mathcal{Q} \setminus (\mathcal{F} \cup \mathcal{O} \cup \mathrm{Ex} \cup \mathit{beam})$:
\State \quad\quad\quad\quad\quad\quad $\mathit{cand} \gets \mathit{cand} \cup \mathrm{extend}(\mathit{beam},\, c,\, s(c)\,(1 - \mathrm{pen}(c)))$
\State \quad \textbf{if} $\mathit{cand} = \emptyset$:\ \textbf{break} \Comment{no feasible extension: terminate early}
\State \quad $\mathit{beams} \gets \mathrm{top}_B(\mathit{cand},\ \text{by cumulative score } G)$
\State $\mathit{Seqs} \gets \mathrm{build}(\mathit{beams})$
\State \Return $\mathit{Seqs}$
\end{algorithmic}
\end{algorithm}

The implementation handles prediction reuse and diversity constraints as follows:

\begin{itemize}
  \item \textbf{Reuse predictions throughout search.} At initialization, the generator combines each candidate's stored prediction vector into a scalar fusion score. It reuses that score throughout search, without calling \ovt{} again. Each round filters candidates, extends prefixes with their scores, and prunes the resulting beams. Separate page evaluation and other generators remain outside this beam-search procedure.
  \item \textbf{Where diversity constraints are applied.} Type-specific rules in $\mathcal{R}$ apply before search. The remaining rules are checked during search against the selected prefix $S_i$ and session exposure set $H$. Separating these checks lets the search use the current prefix when deciding which candidate can fill the next slot.
  \item \textbf{Diversity rules support hard and soft enforcement.} For type-pinned and free slots in Algorithm~\ref{alg:beamsearch}, hard mode admits only extensions that pass the diversity filter; if none survive across the beam, this generator terminates early. Business-pinned and order-preserving slots append their required cards without this filter, so hard mode does not guarantee that every card on the page satisfies all diversity rules. Soft mode can relax the diversity filter and discount the fallback score by $(1-\mathrm{pen}(c))$, while preserving type, reservation, and no-duplicate requirements. Guaranteed-delivery types use this soft fallback. The switch, together with $L$, $B$, and $\mathcal{R}$, is a configuration item of a unified configuration-management platform
  (Section~\ref{subsec:arch-four}), and can be rolled out gradually for each serving scenario.
\end{itemize}

The slot rules, fallback paths, and exclusion sets in Algorithm~\ref{alg:beamsearch} follow the production beam-search implementation. Internal class names and configuration keys are omitted.

\FloatBarrier
\subsubsection{Adapting Generative Recommendation}\label{subsec:generative-adaptation}

Modern recommendation systems also use learned generators to construct candidate recommendation lists, as illustrated by UGR and GRN~\citep{shao2026ugr,feng2021grn}. An autoregressive generator fills the list one position at a time, conditioning each selection on the user context and the items already generated, much as an LLM predicts the next token from its preceding text. The output representation varies: UGR selects directly from the request's candidates, whereas semantic-ID methods such as TIGER encode an item as a sequence of discrete tokens~\citep{rajput2023generative}. OPERA's allocation rules can be applied at this decoding step through a position-dependent eligibility mask. Before selecting the next item, the mask excludes candidates that violate the slot's type or fixed-card requirement, duplicate an earlier selection, are reserved for another slot, or violate applicable hard diversity rules. For probability-based decoding, setting ineligible candidates' logits to $-\infty$ before softmax gives them zero selection probability and normalizes the probabilities over eligible candidates. The generator then selects among the remaining candidates and updates the mask for the next position. For a multi-token semantic ID, masking must retain only token continuations that can resolve to an eligible item. This makes delivery requirements explicit during generation while leaving the model to choose among eligible alternatives. If no eligible continuation remains, the generator must terminate that path or use an explicit fallback that preserves hard requirements; masking alone does not guarantee a complete feasible page. The learned decoder remains a separate computation from OPERA's shared pointwise predictor.

\subsection{The Serving Cost of Re-ranking More Candidates}\label{sec:expansion}

Type-pinning gives the generator more freedom to choose, but its choices still depend on
the available candidates. With the original $1\times$ pool, there may be few alternatives
that satisfy a slot's type and diversity requirements. We therefore use the latency
headroom from Pillar~2 to increase candidate supply.

\subsubsection{How Candidate Count Affects Search Cost}\label{subsec:exp-cost}

At full rollout, fine ranking forwards hundreds of candidates to blending and re-ranking, roughly $8\times$ as many as before. The online A/B experiment measured a gross increase of $8$\,ms in peak-mean response time on the blending side. Section~\ref{subsec:p3-pool-size} reports the business metrics that guided our choice of pool size.

\paragraph{Complexity and online hyperparameters.}
Each round expands $O(BN)$ candidates and prunes by sorting in $O(BN \log BN)$. With incrementally maintained rule counters and constant-time candidate exclusion checks, search takes $O(LBN(\log BN + d))$ time over $L$ rounds, where $d$ is the number of diversity constraints. The retained beam prefixes occupy $O(BL)$ space. Temporary storage is additional: materializing child descriptors for sorting adds $O(BN)$ scratch space, and copying a full prefix into every child can require $O(BNL)$ space and an additional $O(L^2BN)$ time over the search. The production configuration keeps three factors small:

\begin{itemize}
  \item \textbf{The beam width $B$ is single-digit.} With so few beams, the search behaves much like a greedy choice at each slot. Retaining $B > 1$ gives the search alternatives when one prefix cannot fill a later slot under the diversity constraints. This complements soft fallback, although multiple prefixes do not guarantee that a feasible full page exists.
  \item \textbf{The rule count $d$ is also single-digit.} Feasibility checking is a constant factor as the candidate count grows; the total cost is dominated by $LBN \log BN$.
  \item \textbf{The output length $L$ is the number of cards on one page.} The page layout fixes $L$ at a single-digit value. Algorithm~\ref{alg:beamsearch} runs $\min(L,N)$ rounds. Both the original and production configurations have more candidates than slots, so forwarding roughly eight times as many candidates increases the work per round while the number of rounds stays the same. With $L$, $B$, and $d$ fixed, search work scales as $O(N\log N)$ as the pool grows. We do not disclose the exact production values of $L$, $B$, and $d$. The $+8$\,ms figure comes from the online experiment; the analysis here explains only the dependence on $N$.
\end{itemize}

In this heuristic generator, larger search beams do not require additional model evaluations because the search reads predictions that have already been computed. Forwarding more scored candidates from fine ranking adds filtering and sequence-construction work downstream. If an upstream model also scores more items, its extra inference cost must be measured separately.

Our two optimizations reduce different parts of the request path. Lightweight diversification in fine ranking (Section~\ref{subsec:fast-shuffle}) reduces the work done before forwarding candidates; it does not reduce the number of rules checked inside beam search. Parallel sequence generation (Section~\ref{subsec:parallel-gen}) allows independent generators to run concurrently instead of extending the critical path. Forwarding more candidates added $8$\,ms on the blending side, and faster diversification saved $7$\,ms in fine ranking. Across the full request, the measured increase was $1$\,ms. The complexity analysis explains search work but cannot divide those measurements into CPU and model-inference costs.

\subsubsection{Fast Diversification in Fine Ranking}\label{subsec:fast-shuffle}

We replaced MMR-based diversification~\citep{carbonell1998mmr} in \emph{fine ranking} with
a lightweight attribute cap: at most $x$ items may share attribute $a$, such as the same
author. The measured latency change was $-7$\,ms. The cost of the earlier diversification logic grew faster than the candidate count.
Replacing it with the simpler cap freed time to process more candidates downstream.

This check is separate from $\mathrm{Valid}_{\mathcal{R}}$ in the re-ranking beam search
(Section~\ref{subsec:generator}). Fine ranking applies a single coarse pass before
forwarding candidates. Re-ranking checks the applicable diversity rules slot by slot,
using the content type and the prefix already selected for that page. Keeping the earlier check lightweight makes it cheaper to carry more candidates while preserving the information the generator needs to enforce page-level constraints.

\subsubsection{Parallelized Re-Ranking Sequence Generation}\label{subsec:parallel-gen}

The DAG scheduler runs beam-search generation, fallback generation, and generative recommendation (GR) concurrently. This keeps independent work from queuing behind expensive nodes such as real-time inference.

\subsubsection{Accounting for the Latency Cost}\label{subsec:rt-budget}

Forwarding roughly $8\times$ as many candidates per request added $8$\,ms to mean blending-side response time at peak traffic. Faster diversification saved $7$\,ms in fine ranking. With more candidates, faster diversification, and parallel sequence generation in place, mean end-to-end response time at peak traffic rose by $1$\,ms. Timeout and failure rates showed no visible change (Appendix~\ref{subsec:app-serving}).

The measured net cost fit within the latency saved by Pillar~2. At full rollout, the final re-ranker received roughly $8\times$ the original number of candidates per request. At $10\times$, we distinguish two separate questions: Table~\ref{tab:protocol} gives a capacity target for the serving protocol, while Section~\ref{subsec:expansion-only} reports what happened to consumption and effective value score when we forwarded that many candidates under the original allocation rules.
\FloatBarrier
\subsection{Online Results by Allocation Policy and Candidate Count}\label{sec:pillar3eval}

The joint experiment measures the business impact of introducing the allocation policies and forwarding more candidates together. We then compare pool sizes with the Pillar~3 policies held fixed to explain the rollout choice.

\subsubsection{Business Metrics (Joint Experiment)}\label{subsec:p3-biz}

Table~\ref{tab:m2-biz} reports the joint-experiment result for configurable channels, type-pinning, and a higher re-ranking candidate count. The control is the unified pipeline after the earlier serving and late-intervention rollout. Late intervention is reported separately in Section~\ref{sec:lateintervene}; it is not part of this joint treatment.

\begin{table}[!htbp]
\centering
\caption{Business metrics from the joint experiment for Pillar~3, relative to the unified-pipeline baseline after the earlier serving and late-intervention rollout. Table~\ref{tab:p3-pool-size} holds the Pillar~3 allocation settings fixed to measure the effect of pool size alone.}
\label{tab:m2-biz}
\begin{tabular}{lr}
\toprule
\rowcolor{TableHeader}
Metric & Lift \\
\midrule
Consumption PV & $+5.70\%$ \\
\rowcolor{TableStripe}
Watch time & $+2.14\%$ \\
Effective consumption PV & $+13.36\%$ \\
\rowcolor{TableStripe}
IPV & $+12.01\%$ \\
Order count & $+3.59\%$ \\
\rowcolor{TableStripe}
Add-to-cart count & $+6.27\%$ \\
\bottomrule
\end{tabular}
\end{table}
\FloatBarrier

These business metrics reflect the new allocation rules and the higher candidate count together. Results for individual changes must be read against their own A/B controls. For page-level diversity-constraint satisfaction, defined in Appendix~\ref{subsec:app-diversity}, we compare the legacy system with the updated system at the original and higher candidate counts on a subset of traffic.

\subsubsection{Experience and Performance}\label{subsec:p3-exp-perf}

\begin{itemize}
  \item \textbf{User experience.} Measured on a subset of traffic, the updated system raised page-level diversity-constraint satisfaction by $25.84$ percentage points over the legacy baseline even at the original candidate count, leaving limited headroom below full compliance. Forwarding more candidates added a further $0.28$ percentage points, for a total gain of \textbf{$+26.12$ percentage points} over the legacy baseline.
  \item \textbf{Performance.} Mean response time at peak traffic increased by $1$\,ms with the larger candidate set. Faster diversification in fine ranking saved $7$\,ms, offsetting most of the $8$\,ms added in blending. Timeout and failure rates showed no visible change.
\end{itemize}

\subsubsection{Interpreting the Joint-Experiment Results}\label{subsec:p3-read}

Most of the improvement in diversity-constraint satisfaction was already present at the original candidate count. Forwarding more candidates added $0.28$ percentage points to that result. In the joint experiment, effective consumption PV grew faster than consumption PV ($13.36\%$ versus $5.70\%$), and IPV, orders, and add-to-cart counts also rose. These changes describe the combined treatment.

Type-pinning lets the generator choose another eligible card for the same slot. Forwarding more candidates gives it more alternatives. The three configurations show how much the higher candidate count added beyond the policy changes. They do not isolate type-pinning from the other changes at the original candidate count. The consumption and commerce gains in Table~\ref{tab:m2-biz} likewise apply to the combined rollout.
\Needspace{6\baselineskip}
\subsubsection{Choosing How Many Candidates to Re-rank}\label{subsec:p3-pool-size}

We held the Pillar~3 allocation settings fixed and varied only the number of candidates reaching re-ranking per request. The control used the original candidate count ($1\times$). Effective value score was the overall objective. We tracked consumption PV and watch time as guardrails on how much content users consumed and how long they watched. For rollout, we also required the monitored card subtype's share of all served cards to stay at or above its control value.

\begin{table}[!htbp]
\centering
\caption{Pillar~3 results by number of re-ranking candidates per request. Metric values are relative changes from the $1\times$ control with the same allocation settings. The last column tracks the exposure share of the monitored card subtype.}
\label{tab:p3-pool-size}
\small
\begin{tabular}{lrrrr}
\toprule
\rowcolor{TableHeader}
\shortstack[l]{Re-ranking candidates\\($\times$ baseline)} & Consumption PV & Watch time & \shortstack[r]{Effective\\value score} & \shortstack[r]{Subtype\\exposure share} \\
\midrule
$2\times$ & $+5.82\%$ & $+8.14\%$ & $+10.86\%$ & $+2.93\%$ \\
\rowcolor{TableStripe}
$4\times$ & $+8.31\%$ & $+11.14\%$ & $+11.57\%$ & $+0.76\%$ \\
$8\times$ & $+4.86\%$ & $+8.15\%$ & $+11.69\%$ & $+0.56\%$ \\
\rowcolor{TableStripe}
$16\times$ & $+4.61\%$ & $+6.79\%$ & $+13.90\%$ & $-3.17\%$ \\
\bottomrule
\end{tabular}
\end{table}
\FloatBarrier

Consumption PV and watch time rose most at $4\times$ (Table~\ref{tab:p3-pool-size}). Effective value score rose most at $16\times$ ($+13.90\%$), but the monitored subtype's exposure share fell $3.17\%$ below control. At $8\times$, effective value score rose $11.69\%$, both consumption guardrails improved, and the subtype's share was $0.56\%$ above control. We rolled out roughly $8\times$, the largest tested pool that met the exposure requirement.

Section~\ref{subsec:local-optimum} compares the two trials and discusses how fusion objectives and exposure requirements shape that choice.

%% file: figures/fig2a_m2_framework.tex
\begin{figure}[!htbp]
\centering
\includegraphics[width=\linewidth]{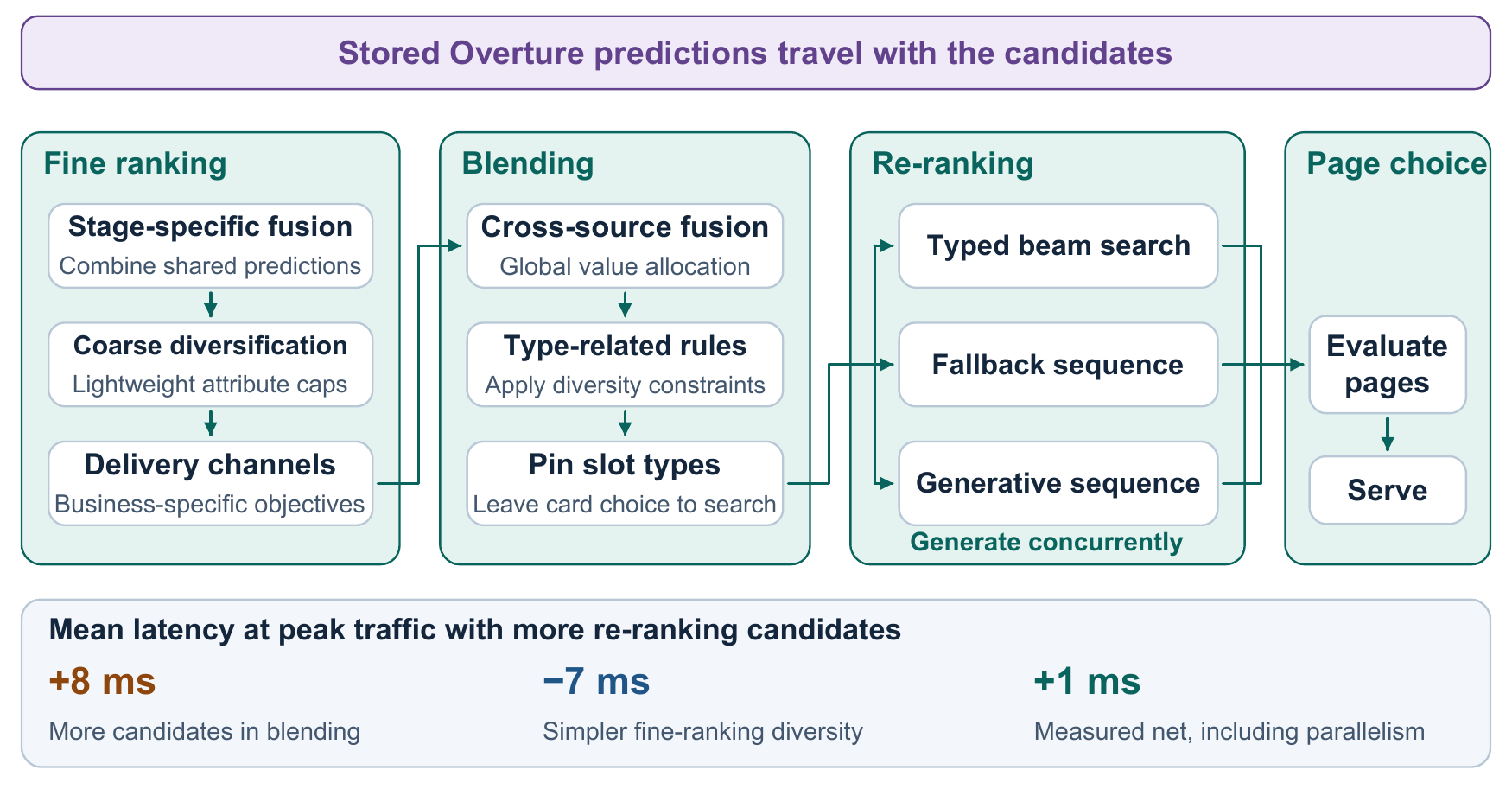}
\caption{How candidate selection and page construction use the shared predictions. Fine ranking applies its fusion formula, coarse diversification, and delivery channels. Blending performs value allocation and type-pinning. Re-ranking runs typed heuristic search, fallback, and generative sequence branches concurrently before page evaluation. Section~\ref{subsec:generator} describes the heuristic adaptation using type-partitioned beam search. The latency breakdown separates the gross cost of forwarding more candidates, the saving from fine ranking, and the measured net change (Section~\ref{subsec:rt-budget}).}
\label{fig:m2-framework}
\end{figure}

%% file: figures/fig8_guaranteed_channel.tex
\begin{figure}[!htbp]
\centering
\includegraphics[width=\linewidth]{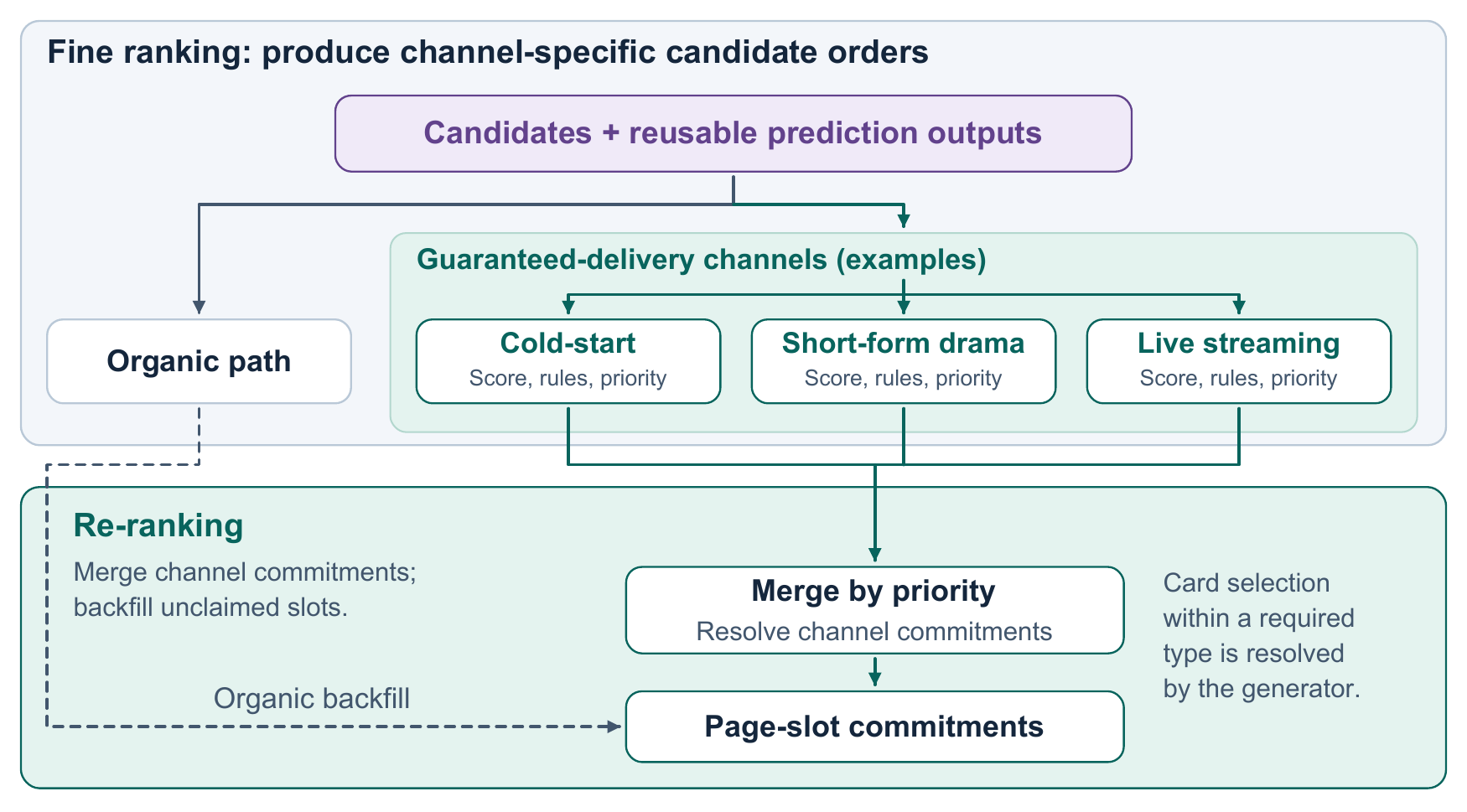}
\caption{The organic path and example guaranteed-delivery channels: cold-start, short-form drama, and live streaming. Fine ranking reuses the predictions to order candidates according to each channel's objective and diversity rules. Re-ranking resolves competing channel commitments by priority, with organic candidates backfilling unclaimed slots. Figure~\ref{fig:beamsearch} shows how the generator selects a card when a commitment specifies only a type.}
\label{fig:guaranteed-channel}
\end{figure}

%% file: figures/fig9_beamsearch.tex
\begin{figure}[tbp]
\centering
\includegraphics[width=\linewidth]{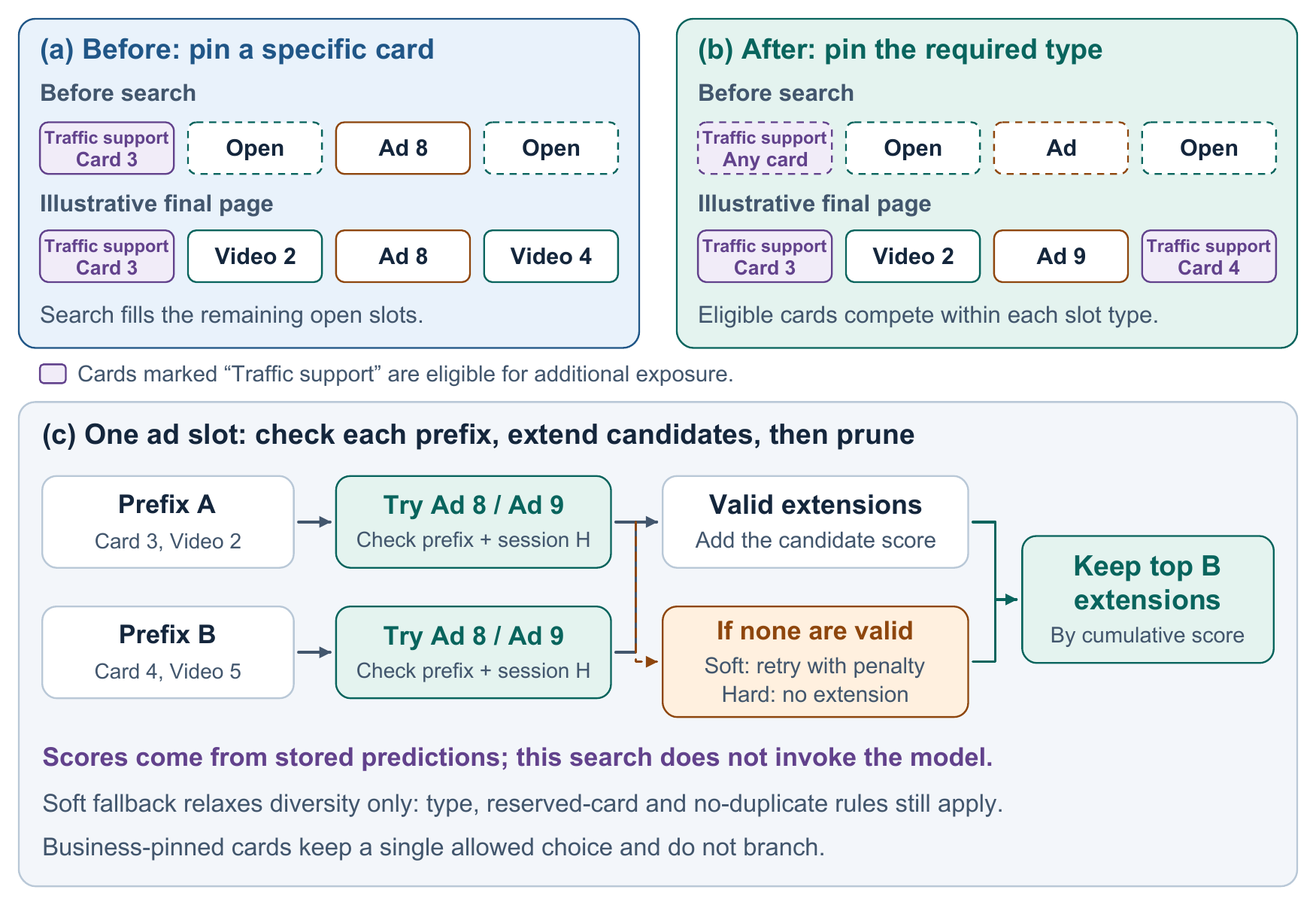}
\caption{Adapting heuristic sequence generation to type-based slot commitments through beam search. (a,b) A type requirement allows eligible cards to compete where the legacy scheme fixed a specific card. (c) For an illustrative advertising slot, candidate filtering checks each prefix together with the session history. Valid extensions use the stored score; soft fallback discounts the score while retaining type and exclusion rules. The search retains the top-$B$ extensions by cumulative score (Algorithm~\ref{alg:beamsearch}). Card identifiers are illustrative.}
\label{fig:beamsearch}
\end{figure}

%% file: sections/04_back.tex
\FloatBarrier
\Needspace{6\baselineskip}
\section{Discussion and Deployment Lessons}\label{sec:discussion}

During the video-feed migration, we had to decide which policies could reuse a prediction and which needed the final page order. Dynamic card insertion illustrates why that distinction matters. The two video-feed trials and a separate purchase-oriented feed illustrate how the ranking objective influences which candidates reach re-ranking and how many the system can use.

\subsection{Staged Migration and Validation}\label{subsec:release-order}\label{sec:deployment}\label{subsec:patterns}\label{subsec:run-status}

We moved all video-feed traffic to the unified pipeline in stages over 2025 and 2026. We introduced it in the order \textbf{framework $\rightarrow$ data $\rightarrow$ model $\rightarrow$ mechanism}, with validation before each traffic increase. This separated changes to prediction quality, serving cost, and allocation behavior, making regressions easier to locate. Table~\ref{tab:release-order} summarizes the checks used at each step.

\begin{table}[!htbp]
\centering
\caption{Release order and acceptance criteria. Monitoring must be in place during the framework step before traffic can increase in the subsequent steps.}\label{tab:release-order}
\small
\begin{tabular}{L{0.12\linewidth} L{0.35\linewidth} L{0.43\linewidth}}
\toprule
\rowcolor{TableHeader}
Step & Change & Acceptance criterion \\
\midrule
Framework & Migrate orchestration to a DAG-based framework; centralize configuration; complete logging and monitoring & The new and legacy pipelines produce identical outputs; monitoring and intermediate-artifact logging are \emph{already in place before traffic is ramped up} \\
\addlinespace[2pt]
\rowcolor{TableStripe}
Data & Unified event tracking; a unified label table; real-time training samples & Online--offline consistency and sample-production timeliness meet the target \\
\addlinespace[2pt]
Model & Deploy \ovt{}, then test the two-to-one scoring-call merge separately & Assess the shared model's task- and content-specific quality; for the call merge, require stable core metrics and replay agreement (Section~\ref{subsec:equivalence}) \\
\addlinespace[2pt]
\rowcolor{TableStripe}
Mechanism & Guaranteed-delivery channel; type-pinning generator; more candidates for re-ranking & Enough time to process the additional candidates; diversity-constraint satisfaction rate does not drop \\
\bottomrule
\end{tabular}
\end{table}

Monitoring was part of the first release. Before changing the data or model, the framework had to expose scores, candidate sets, and rankings. During canary rollout, these intermediate states helped us locate score-distribution drift and changes in candidate composition that end-to-end metrics alone did not explain. We kept release steps reversible and checked each stage before proceeding.

The two-to-one scoring merge needed its own acceptance test. Sharing a model does not establish that its two serving calls receive equivalent inputs. We first compared predictions and rankings on the same batch, then checked online outcomes (Sections~\ref{subsec:equivalence} and~\ref{subsec:merge-conditions}). If those checks fail, the differing inputs and objectives need investigation before inference is consolidated. The checks used here concern a merge across stages; a merge within one stage would need criteria appropriate to that setting.

We also measured serving savings before using that time to re-rank more candidates. The latency measurements in Sections~\ref{subsec:p2-budget} and~\ref{subsec:rt-budget} support this sequence for our video feed, but we did not compare it with a rollout in the reverse order. These changes were evaluated over successive iterations with their respective controls, rather than as one experiment measuring the complete redesign.

\FloatBarrier
\subsection{Position-Dependent Decisions and the Served Order}\label{sec:lateintervene}\label{subsec:prb-def}\label{subsec:dynamic-insert}\label{subsec:p2-biz}

A policy tied to an item's displayed position needs the served order, even when fine ranking and blending reuse the same predictions. Diversity constraints and business rules can change that order after fine ranking. For example, candidates $c_1,c_2,c_3,c_4$ may become $c_1,c_3,c_4,c_2$ when two same-category cards must be separated. A trigger calculated from the earlier position of $c_2$ would then fire too early. The relevant check is whether the policy makes the same decision under both orders; a high overall rank correlation can conceal a mismatch for the affected item.

Dynamic card insertion provided a concrete example. The video feed requests additional content when the user reaches a specified browsing position. Its trigger threshold depends on an item's position. We moved that calculation from fine ranking to the shared blending and re-ranking service, where it uses the final served position. This timing change was evaluated separately from the inference merge.

\begin{table}[!htbp]
\centering
\caption{Dynamic card insertion after late intervention, by traffic segment: inserted-card
PV and effective value score.}\label{tab:dynamic-insert}
\small
\begin{tabular}{lrr}
\toprule
\rowcolor{TableHeader}
Segment & Inserted-card PV & Effective value score \\
\midrule
Dynamic segment & $+15.42\%$ & $+11.19\%$ \\
Non-dynamic segment & $-3.13\%$ & $+0.42\%$ \\
\bottomrule
\end{tabular}
\end{table}
\FloatBarrier

Table~\ref{tab:dynamic-insert} reports the segment-level results. Inserted-card PV and effective value both increased in the dynamic segment. In the non-dynamic segment, inserted-card PV decreased while effective value rose slightly. The latter result does not establish an improvement per exposure: the experiment does not provide a common exposure denominator or a breakdown of the composite value score.

In the A/B test of the revised insertion trigger, \textbf{overall consumption PV rose by $4.02\%$, watch time by $0.20\%$, and effective value score by $5.57\%$}. Correcting the trigger timing is consistent with these observations, but the segment's traffic share is unavailable, so we cannot calculate its contribution to the aggregate change or attribute the watch-time and value gains to individual behaviors.

This case illustrates why policy correctness needs its own check after predictions are shared: the position used by a policy must match the order shown to the user. These policy results are separate from both the serving-cost measurements in Section~\ref{sec:pillar2eval} and the joint test of channels, type-pinning, and a higher re-ranking candidate count in Section~\ref{subsec:p3-biz}; they do not isolate the infrastructure's contribution to the business gains.

\FloatBarrier
\subsection{Configuration and Operational Ownership}\label{subsec:config-gov}\label{subsec:ops-lessons}\label{subsec:defense}

A common pipeline still needs configurable policies for content types with different objectives. Algorithm teams own allocation objectives, delivery requirements, and sample tracking; engineering teams own service integration and reliability. Shared approval, change tracking, and canary-release controls let these responsibilities meet at an explicit interface. This reduces the need to rebuild the serving path for each policy experiment (Section~\ref{subsec:arch-four}).

The interfaces must preserve the choices each business needs. Configurable channels expose selection objectives and delivery priorities (Section~\ref{subsec:guaranteed-channel}). Type-pinning reserves a content type while leaving the item choice to page generation (Section~\ref{subsec:type-pinning}). This flexibility applies to type-based guarantees; explicit business reservations can still fix a particular card. Their effect on diversity satisfaction and the additional effect of forwarding more candidates must be evaluated separately.

We retained two checks after rollout. First, each new protocol field must identify its consumer and pass a release check; fields are fetched where they are used rather than accumulated throughout the request. Second, a recurring offline check compares the rank used by each position-dependent policy with the final served rank. Traffic-support weights and concentration constraints can have the same dependency as dynamic insertion. We audited those policies after the serving redesign, although the detailed audit results are outside this report. These checks address payload growth and stale ranking inputs; the diversity checks inside page generation serve a different purpose.

\subsection{Coordinating Objectives Across Stages}\label{subsec:local-optimum}

An item that falls below the fine-ranking cutoff is lost to the page generator, even if it would have been a good fit for a later slot. Sharing the predictor makes scores available at both stages, but each stage still chooses how to weight them. We varied the number of candidates reaching re-ranking in two trials, first under the original allocation rules and later with channel quotas and type-pinning.

Figure~\ref{fig:expansion-curve} shows why we read effective value score alongside the two consumption guardrails. Under the original allocation rules, the score rose at every tested size even as consumption PV fell. At $8\times$, the score gained $3.28\%$, while consumption PV fell $10.28\%$ and watch time fell $1.41\%$. Fusion weights also mattered. In a separate $4\times$ comparison, adjusting the weights reversed the decline in watch time (Table~\ref{tab:p2-pool-size}).

\input{figures/fig10_expansion_curve}

Pillar~3 uses channel quotas to preserve a choice of content types for re-ranking. A type that ranks poorly under the main feed objective can still supply candidates through its own channel. When a slot calls for that type, the page generator can choose an eligible card that fits the rest of the page (Sections~\ref{subsec:guaranteed-channel} and~\ref{subsec:type-pinning}).

With these rules, effective value score, consumption PV, and watch time all exceeded the Pillar~3 control at every tested size. A separate exposure requirement determined the rollout limit. At $16\times$, the overall score rose most, but the monitored subtype's exposure share fell $3.17\%$. At $8\times$, its share stayed $0.56\%$ above control, so we chose that size for rollout (Table~\ref{tab:p3-pool-size}). Each trial used its own $1\times$ control. Quantifying the contribution of quotas would require varying them separately and tracking the mix of content entering re-ranking.
\FloatBarrier

\Needspace{8\baselineskip}
\subsection{Applying OPERA's Design to a Purchase-Oriented Recommendation Feed}\label{subsec:purchase-feed}

In the video feed, OPERA shares predictions across fine ranking and blending while each stage keeps its own selection rules. A purchase-oriented recommendation feed takes this idea further. Its second-hop recommendations mix organic content, growth promotions, ads, and live streams. Purchases provide a common objective across these sources, so more of the selection can wait until candidates compete in the same pool.

Previously, fine ranking scored over a thousand organic candidates, but the organic and growth pipelines each forwarded at most four cards per request. We removed their separate score fusion, sorting, and sequence selection, along with the early quota cutoffs. The full organic pool and all growth candidates that pass eligibility checks can now enter re-ranking. The final re-ranker can therefore choose from roughly a thousand candidates per request. In the video feed, by comparison, we chose hundreds per request for rollout because forwarding still more candidates reduced a monitored subtype's exposure share (Section~\ref{subsec:p3-pool-size}).

Moving a pool of this size between services had a measurable cost. Products, short videos, and live streams already used a shared prediction framework, but sequence generation initially ran in a separate service. Sending the full pool to that service added at least $6$\,ms of I/O in a preliminary test. We moved re-ranking into the main recommendation service so it could merge candidates, generate sequences, and evaluate them locally.

The merged pool also changed how ads compete. We raised the ad limit at the re-ranking entrance from four to ten per request and allowed ads to change order according to their value in the mixed feed. The blended ranking uses generalized second-price charging. Across the shared pool, the system computes rank-based scores and combines recommendation value, exposure controls, growth value, and monetization in one value function. It then sorts, deduplicates, and filters the candidates. The earlier system returned one sequence from beam search. In the new system, beam search and a generative re-ranking model propose sequences, and an evaluator selects the final sequence in context.

Table~\ref{tab:purchase-feed-ab} reports two separate online A/B experiments. The first measures outcomes across the broader recommendation feed. The second measures the post-purchase feed against its own control. The lifts reflect the combined serving and ranking changes in each experiment.

\begin{table}[!htbp]
\centering
\caption{Online results for purchase-oriented recommendations. Each column gives relative changes from that experiment's control.}\label{tab:purchase-feed-ab}
\small
\begin{tabular}{lrr}
\toprule
\rowcolor{TableHeader}
Metric & Broader recommendation feed & Post-purchase feed \\
\midrule
Product detail page clicks (IPV) & $+1.00\%$ & $+5.70\%$ \\
\rowcolor{TableStripe}
Core IPV & $+2.13\%$ & $+7.27\%$ \\
One-day first-touch order count & $+2.21\%$ & $+1.78\%$ \\
\rowcolor{TableStripe}
One-day first-touch transaction value & $+0.53\%$ & $+1.17\%$ \\
\bottomrule
\end{tabular}
\end{table}
\FloatBarrier

\Needspace{6\baselineskip}
\subsection{Limitations and Scope}\label{subsec:limitations}

\begin{itemize}
  \item \textbf{Deployment scope.} The three-pillar evaluation covers the video feed. The purchase-oriented feed adapts the architecture to a different objective and reports separate online experiments (Section~\ref{subsec:purchase-feed}). The replay NDCG values above $0.997$ apply to the video feed's scoring-call merge. Each deployment needs its own replay and online acceptance criteria.
  \item \textbf{Evidence across iterations.} We evaluated changes as they were introduced. The reported effects are point estimates relative to each experiment's control (Section~\ref{subsec:metrics-convention}).
  \item \textbf{Mixed online outcomes.} In the fused-model A/B test, consumption PV fell while watch time and several engagement metrics rose (Section~\ref{subsec:online-ab}).
  \item \textbf{Limited mechanistic attribution.} The first three rows of Table~\ref{tab:p2-pool-size} vary only pool size. They cannot distinguish a shift in the candidate distribution from a mismatch between that distribution and the original fusion weights. The $N\log N$ heuristic search-cost scaling in Section~\ref{subsec:exp-cost} comes from complexity analysis; it is not a breakdown of measured latency.
  \item \textbf{Long-term outcomes.} We do not disclose the exact observation windows or traffic fractions. The evaluation does not yet cover longer-term outcomes such as retention.
\end{itemize}

\FloatBarrier
\Needspace{6\baselineskip}
\section{Conclusion and Future Work}\label{sec:conclusion}

\subsection{Conclusion}\label{subsec:concl}

\sys{} unified the training inputs for fine ranking and blending and deployed \ovt{} as a shared scorer. Business-specific allocation policies, lightweight candidate preparation, and parallel sequence generation let the final re-ranker choose from hundreds of candidates per request at full rollout, roughly $8\times$ as many as before. The online test with more candidates measured a net latency increase of $1$\,ms. Reusing one inference call cut end-to-end response time by $9$\,ms in the merge experiment. The separate serving architecture rollout reduced mean response time at peak traffic by $31$\,ms and P99 by $61$\,ms. The two trials leave an open question. How should fusion weights and objectives change as more candidates reach re-ranking?

On video, the shared model stayed close to the fine-ranking baseline and improved on all four metrics reported against the blending baseline (Table~\ref{tab:gauc-blend}). In the subsequent joint experiment with new allocation rules and more re-ranking candidates, effective consumption PV increased by $13.36\%$. In the diversity comparison on a subset of traffic, page-level diversity-constraint satisfaction for the updated system with more candidates increased by $26.12$ percentage points over the legacy baseline. These results show the benefit of sharing computation while leaving clear work to do on content-specific training and allocation.
\subsection{Future Work}\label{subsec:future}

The remaining latency budget creates three directions for further work:

\begin{enumerate}
  \item \textbf{Evaluate how to spend the remaining serving budget.} Re-ranking more candidates used little of the $31$\,ms saved by Pillar~2. We plan to evaluate both model-side improvements to \ovt{} and candidate pools beyond the current roughly $8\times$ production tier. The $10\times$ protocol projection in Table~\ref{tab:protocol} remains a capacity target; further rollout needs measured latency and page-quality checks under the chosen fusion weights.
  \item \textbf{Test cross-stage objective coordination.} Vary objective alignment separately from the number of re-ranking candidates to test whether it helps useful candidates survive earlier cutoffs. Evaluate this change together with guaranteed delivery and diversity, retaining hard slot commitments and the soft or hard diversity handling in Section~\ref{subsec:generator}. Measure both ranking quality and constraint satisfaction; the reweighting result in Section~\ref{subsec:local-optimum} motivates this test but does not establish its outcome.
  \item \textbf{Extend type-pinning to explicit business reservations.} These requirements still fix a particular card to a slot. Replacing them with a content type and segment-level constraints may allow more flexibility, but that approach remains to be validated.
\end{enumerate}

Evaluating model quality, serving cost, and allocation outcomes separately made this migration easier to diagnose and release. The next step is to improve cross-stage objectives and content-specific quality while retaining the measured serving savings.

%% file: figures/fig10_expansion_curve.tex
\begin{figure}[!htbp]
\centering
\includegraphics[width=\linewidth]{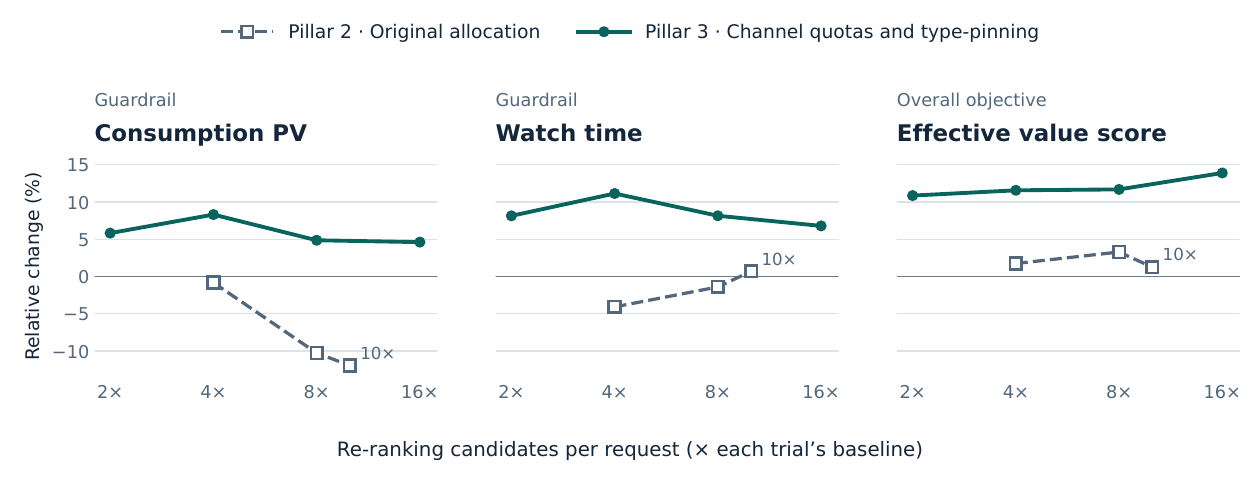}
\caption{Effect of re-ranking more candidates per request under two allocation policies (Tables~\ref{tab:p2-pool-size} and~\ref{tab:p3-pool-size}). Effective value score summarizes the overall outcome. Consumption PV and watch time serve as guardrails. All three panels show relative changes from each trial's own $1\times$ control. The Pillar~2 curve uses the original fusion weights at every size.}
\label{fig:expansion-curve}
\end{figure}

%% file: sections/05_appendix.tex
\clearpage
\appendix

\section{Author List}\label{sec:app-authors}

\begingroup
\newcommand{\corecontributor}{\textsuperscript{\scalebox{0.76}{\ding{117}}}}
\raggedright
Ge~Fan\corecontributor, Chenyi~Wang\corecontributor, Sitong~Lu\corecontributor,
Xinran~Fan\corecontributor, Kai~Meng\corecontributor, Cong~Luo\corecontributor,
Xinao~Wang\corecontributor, Huabin~Chen\corecontributor, Shuyan~Liu\corecontributor,
Huiping~Chu\corecontributor, Jialin~Liu\corecontributor, Minxuan~Wu, Xuwen~Wang,
Weimin~Li, Yuanxi~Ma, Fangmei~Zhu, Jinguo~Gao, Nan~Zhao, Yang~Fu, Han~Zhu, and Bo~Zheng.\par

\corecontributor\,Core Contributors\par
\endgroup

\section{Metric Definitions}\label{sec:app-metrics}

We aggregate business metrics over the recommendation scenario and reporting window used in each experiment. PV counts events; UV counts distinct users. Relative changes are measured against that experiment's control. The comparisons from individual tests, joint experiments, and trials that vary the re-ranking candidate count use different controls, as described in Section~\ref{subsec:metrics-convention}.

\subsection{Consumption and Commerce Metrics}\label{subsec:app-business}

\begin{itemize}
  \item \textbf{Consumption PV.} The total number of content-consumption events generated by users in the scenario.
  \item \textbf{Watch time.} The total time users spend consuming content in the scenario, summed over all content-consumption events.
  \item \textbf{Interaction PV.} The total number of interaction events generated by users in the scenario.
  \item \textbf{Interaction UV.} The number of distinct users who perform at least one interaction in the scenario during the reporting window.
  \item \textbf{Subtype exposure share.} The number of served cards of the monitored subtype divided by the total number of served cards. Table~\ref{tab:p3-pool-size} reports the relative change in this share from the $1\times$ control with the same allocation settings.
  \item \textbf{Effective consumption PV.} The total number of content-consumption events that meet the effective-consumption criterion. Qualifying events include, for example, playback longer than $k$ seconds or a positive action such as a click or comment. Here $k$ is the configured duration threshold; it is not assigned a numerical value in this report.
  \item \textbf{Effective value score.} A weighted combination of sub-metrics that represent the overall user experience, including viewing PV, clicks, comments, and other positive engagement. It serves as a composite measure of users' overall satisfaction with the service.
  \item \textbf{IPV.} The total number of user clicks into product-detail pages.
  \item \textbf{Order count.} The total number of orders placed by users.
  \item \textbf{Add-to-cart count.} The total number of times users add a product to the shopping cart.
  \item \textbf{Purchase-oriented feed attribution metrics (Section~\ref{subsec:purchase-feed}).} \emph{Core IPV} tracks product-detail-page clicks under the purchase-oriented feed's primary business definition. \emph{One-day first-touch order count} and \emph{one-day first-touch transaction value} track the number of orders and total transaction value credited to the feed within one day under first-touch attribution.
\end{itemize}

Writing the component metrics of the effective value score as $M_1,\ldots,M_J$ gives
\begin{equation}
  \mathrm{EVS}=\sum_{j=1}^{J}\beta_j M_j,
  \label{eq:effective-value}
\end{equation}
where $\beta_j$ is the configured weight of component $j$. The definition specifies the weighted combination without disclosing the production weights.

\subsection{Page-Level Diversity-Constraint Satisfaction}\label{subsec:app-diversity}

The \textbf{diversity-constraint satisfaction rate} measures how often the entire served page satisfies the applicable diversity constraints. A page succeeds only if every item on that page passes every applicable diversity check. A violation by any item makes that page unsuccessful.

Let $\mathcal{P}$ be the set of evaluated served pages, $S_p$ the ordered items on page $p$, and $\mathcal{R}_p$ the applicable diversity rules. Define $r(c,S_p,H_p)\in\{0,1\}$ to indicate whether item $c$ satisfies rule $r$ in the context of the page and, where relevant, the session history $H_p$. Then
\begin{equation}
  \mathrm{DCSR}
  =
  \frac{1}{|\mathcal{P}|}
  \sum_{p\in\mathcal{P}}
  \mathbb{1}\!\left[
    r(c,S_p,H_p)=1
    \quad\text{for all }c\in S_p,\ r\in\mathcal{R}_p
  \right].
  \label{eq:diversity-success}
\end{equation}
The denominator is the number of evaluated pages, not the number of cards or individual rule checks; in this report, the comparison is measured on a subset of traffic rather than full production traffic. Following our reporting convention of withholding internal baseline levels, we report only percentage-point changes rather than absolute satisfaction rates. Differences are calculated from the unrounded measurements and reported to two decimal places (for example, $+26.12$ percentage points for the updated system with more candidates over the legacy baseline). Throughout the report, \emph{diversification} names the ranking mechanism, while \emph{diversity-constraint satisfaction rate} names this page-level metric.

\subsection{Offline Ranking Quality}\label{subsec:app-ranking}

For each model and prediction objective, we compute metrics separately for each reported group of samples, such as video or advertising. Let $\mathcal{I}_u$ denote the samples belonging to user $u$ in that group, $n_u=|\mathcal{I}_u|$ their count, $y_{ui}$ the observed label, and $s_{ui}$ the prediction score. Comparisons are made within a user over the evaluation window; they are not restricted to a single request. In Table~\ref{tab:gauc-blend}, Cons.~4 is evaluated with RAUC against the blending baseline and with WRAUC against the fine-ranking baseline.

\paragraph{Group AUC (GAUC).}
For a binary objective, the evaluator first computes the AUC of each user's labels and predictions:
\begin{equation}
  \mathrm{AUC}_u
  =\operatorname{AUC}\!\left(\{(y_{ui},s_{ui}):i\in\mathcal{I}_u\}\right).
  \label{eq:user-auc}
\end{equation}
Users whose positive-label fraction is too close to zero or one are excluded. Specifically, let $p_u$ be the fraction $n_u^{-1}\sum_i y_{ui}$ rounded to eight decimal places, as in the evaluator, and define $\mathcal{U}_{\mathrm{AUC}}=\{u:10^{-6}<p_u<1-10^{-6}\}$. GAUC averages the eligible users' AUCs with sample-count weights:
\begin{equation}
  \mathrm{GAUC}
  =
  \frac{\displaystyle\sum_{u\in\mathcal{U}_{\mathrm{AUC}}}n_u\,\mathrm{AUC}_u}
       {\displaystyle\sum_{u\in\mathcal{U}_{\mathrm{AUC}}}n_u}.
  \label{eq:gauc}
\end{equation}
Each user's AUC is rounded to eight decimal places before aggregation, as is the final GAUC. The evaluation query does not specify how its AUC function handles tied predictions.

\paragraph{RAUC.}
For an ordered target such as Cons.~4, define the comparable pairs for user $u$ as
\begin{equation}
  \mathcal{Q}_u
  =\{(i,j)\in\mathcal{I}_u\times\mathcal{I}_u:y_{ui}>y_{uj}\},
  \qquad q_u=|\mathcal{Q}_u|.
  \label{eq:rauc-pairs}
\end{equation}
For Cons.~4, $y_{ui}$ is the observed duration for sample $i$ from user $u$. For each pair with different labels, the strict comparison keeps only the direction from the higher label to the lower one. Pairs with equal labels, including self-pairs, are excluded. Let
\begin{equation}
  c_u=\sum_{(i,j)\in\mathcal{Q}_u}\mathbb{1}[s_{ui}>s_{uj}]
  \qquad\text{and}\qquad
  \mathrm{RAUC}_u=\frac{c_u}{q_u}\quad(q_u>0).
  \label{eq:user-rauc}
\end{equation}
A pair counts as correctly ordered only when the higher-label sample also has a strictly higher prediction. A prediction tie therefore contributes zero to $c_u$ while remaining in $q_u$. With $\mathcal{U}_{\mathrm{R}}=\{u:q_u>0\}$, the reported RAUC is
\begin{equation}
  \mathrm{RAUC}
  =\frac{\displaystyle\sum_{u\in\mathcal{U}_{\mathrm{R}}}c_u}
        {\displaystyle\sum_{u\in\mathcal{U}_{\mathrm{R}}}q_u}
  =\frac{\displaystyle\sum_{u\in\mathcal{U}_{\mathrm{R}}}q_u\,\mathrm{RAUC}_u}
        {\displaystyle\sum_{u\in\mathcal{U}_{\mathrm{R}}}q_u}.
  \label{eq:rauc}
\end{equation}
The evaluator forms pairs within the same user, model, and content type, then pools the counts across users. Every comparable pair receives equal weight. Equivalently, each user's RAUC is weighted by the number of comparable pairs, $q_u$. The denominator counts only pairs with strictly different labels; it excludes equal-label and self-pairs produced by the self-join. Users with no comparable pairs contribute to neither sum. GAUC and RAUC are undefined when their respective eligible-user sets are empty.

\paragraph{Weighted RAUC (WRAUC).}
WRAUC uses the same within-user pairs as RAUC for Cons.~4. Each pair is weighted by the difference in actual watch time between its two samples. Write $t_{ui}=y_{ui}$ for the actual watch time of sample $i$. For each pair $(i,j)\in\mathcal{Q}_u$, its weight is $w_{uij}=t_{ui}-t_{uj}>0$. The implemented metric is
\begin{equation}
  \mathrm{WRAUC}
  =\frac{\displaystyle\sum_u\sum_{(i,j)\in\mathcal{Q}_u}
              (t_{ui}-t_{uj})\,\mathbb{1}[s_{ui}>s_{uj}]}
        {\displaystyle\sum_u\sum_{(i,j)\in\mathcal{Q}_u}
              (t_{ui}-t_{uj})}.
  \label{eq:wrauc}
\end{equation}
Pairs are formed only within the same user, model, and content type. The numerator and denominator then sum directly across users. Pairs with equal watch times are excluded. If predictions tie, the pair adds nothing to the numerator, but its positive watch-time difference remains in the denominator. The metric is undefined when the denominator is zero.

This weighting gives more influence to pairs with larger differences in actual consumption. For example, a 60-second versus 10-second pair carries ten times the weight of a 60-second versus 55-second pair. In our experience, emphasizing these larger watch-time gaps makes the offline metric more consistent with online results.

\subsection{Cross-Stage Consistency}\label{subsec:app-consistency}

\paragraph{HR@N (Top-$N$ hit rate).}
In this report, HR@N is the overlap between the fine-ranking and blending Top-$N$ sets for the same request and prediction objective. Let $T_{\mathrm{fine}}^N(p)$ and $T_{\mathrm{blend}}^N(p)$ denote those two sets for request $p$. The per-request metric is
\begin{equation}
  \mathrm{HR}@N(p)
  =
  \frac{|T_{\mathrm{fine}}^N(p)\cap T_{\mathrm{blend}}^N(p)|}{N}.
  \label{eq:app-hr-request}
\end{equation}
An item is a hit only if the same item identifier appears in both sets. For a set $\mathcal{P}_N$ of evaluated requests with at least $N$ candidates in each stage, the reported metric is
\begin{equation}
  \mathrm{HR}@N
  =
  \frac{1}{|\mathcal{P}_N|}
  \sum_{p\in\mathcal{P}_N}\mathrm{HR}@N(p).
  \label{eq:app-hr-mean}
\end{equation}
Each stage's ranking order for the evaluated objective determines Top-$N$ membership, including its tie-breaking. Baseline and experimental arms are averaged separately. This is a cross-stage agreement metric: it does not use a relevance label to define a hit. Equation~\eqref{eq:hr-topn} gives the equivalent indicator form used in Section~\ref{subsec:consistency}.

\paragraph{Mean squared error (MSE).}
For $m$ paired values $a_i$ and $b_i$ on the same scale,
\begin{equation}
  \mathrm{MSE}
  =
  \frac{1}{m}\sum_{i=1}^{m}(a_i-b_i)^2.
  \label{eq:mse}
\end{equation}
For prediction error, these values are a prediction and its observed target. For cross-stage agreement, they are the fine-ranking and blending scores for the same candidate, request, and objective. Lower MSE then means closer agreement between the prediction paths.

The replay comparison in Table~\ref{tab:equivalence} uses root mean squared error (RMSE) for the same kind of paired predictions:
\begin{equation}
  \mathrm{RMSE}=\sqrt{\frac{1}{m}\sum_{i=1}^{m}(a_i-b_i)^2}.
  \label{eq:rmse}
\end{equation}
All five objectives in Table~\ref{tab:equivalence}---Consumption 1/2 and Interaction 1/2/3---produce scores in $[0,1]$. RMSE is expressed on this original score scale. Neither RMSE nor MSE between two prediction paths measures accuracy against observed outcomes.

\paragraph{NDCG for scoring-path agreement.}
In Table~\ref{tab:equivalence}, the blending scores serve as the reference relevance values for assessing the ranking induced by fine-ranking scores. The evaluation uses the full blending-stage candidate set without Top-$K$ truncation. This is a directional comparison against the blending scoring path, rather than an evaluation against observed user-behavior labels. A high value therefore indicates agreement with that reference ordering; it does not establish prediction accuracy against user outcomes.

\subsection{Cons.~2 Label Threshold for Live Streams}\label{subsec:app-live-completion}

For a live-stream sample, the Cons.~2 label under model configuration $m$ is
\begin{equation}
  y_{2,m}^{\mathrm{live}}
  =
  \mathbb{1}\!\left[
    t
    \ge
    \tau_m
  \right],
  \qquad m\in\{\mathrm{base},\mathrm{unified}\},
  \label{eq:live-completion}
\end{equation}
Here $t$ is the observed duration and $\tau_m$ is the threshold for configuration $m$. The baseline and unified model use different thresholds, so an observation between those thresholds receives different labels. We leave the thresholds and any coefficients used to compute them as symbols because their production values are not disclosed.

\Needspace{14\baselineskip}
\subsection{Serving Latency and Reliability}\label{subsec:app-serving}

End-to-end latency is the time from receiving a feed request to returning the response. The peak-traffic mean averages this time over requests served during peak traffic. P99 and P99.9 are the 99th and 99.9th percentiles of request latency.

\begin{table}[!htbp]
\centering
\caption{Serving latency in the video feed. Each row identifies the change evaluated and where latency was measured.}\label{tab:app-serving}
\small
\begin{tabular}{L{0.25\linewidth} L{0.34\linewidth} L{0.34\linewidth}}
\toprule
\rowcolor{TableHeader}
Deployment stage & What changed & Measured latency change \\
\midrule
Pillar~2\newline Serving architecture rollout & Deployed the new serving architecture across the video feed. & Peak-traffic mean fell by $31$\,ms end to end, excluding the scoring merge. P99 fell by $61$\,ms and P99.9 by $70$\,ms. \\
\rowcolor{TableStripe}
Pillar~2\newline Scoring merge & Blending reused fine-ranking predictions, removing the second scoring call. & End-to-end response time fell by $9$\,ms in a separate experiment. \\
\midrule
Pillar~3\newline Faster diversification & Fine ranking replaced MMR-based diversification with a cap on items sharing the same attribute. & Fine-ranking diversification took $7$\,ms less. \\
\rowcolor{TableStripe}
Pillar~3\newline More re-ranking candidates & Sent roughly $8\times$ as many candidates per request to re-ranking. & Mean response time on the blending side rose by $8$\,ms at peak traffic. \\
Pillar~3\newline Combined deployment & Served the larger pool with faster diversification and parallel sequence generation. & Mean end-to-end response time rose by $1$\,ms at peak traffic in the online test. \\
\bottomrule
\end{tabular}
\end{table}
\FloatBarrier

After the Pillar~2 architecture rollout, the request failure rate fell from $0.06\%$ to $0.0\%$ at the reported precision. The share of requests returning an empty result fell from $0.11\%$ to $0.04\%$. In the Pillar~3 test with more re-ranking candidates, timeout and failure rates showed no visible change.